# How To Make Good AFM Tip Terminations?

*Mithun Manikandan, Paolo Nicolini, Prokop Hapala**

Institute of Physics (FZU), Czech Academy of Sciences, Na Slovance 2, 182 00 Prague, Czech Republic

* hapala@fzu.cz

Bond-resolved atomic force microscopy provides a unique capability for single-molecule chemical analysis, yet image contrast depends critically on the chemical and mechanical properties of the tip apex. This complicates image interpretation but also offers opportunities to design probes with tailored chemical sensitivity. To establish general design principles and aid interpretation of images obtained with unknown tip terminations, we systematically investigate 185 combinations of molecular tips and organic samples. Our computational approach combines probe-particle simulations with directly calculated density functional theory interaction energies, efficiently sampled and reconstructed by kriging, avoiding the need for tip-specific empirical interaction parameters. We identify the properties that make carbon monoxide (CO) an effective structural probe, as well as alternative terminations providing similar or complementary contrast, particularly sensitive to lone pairs and hydrogen-bonding sites. We show that atomic force microscopy contrast depends not only on the chemical nature of the probing atom but also on the geometry and spatial charge distribution of the entire molecular termination. For more strongly interacting terminations, increasing the lateral stiffness substantially suppresses geometrical distortions while retaining characteristic chemical contrast at sufficiently large tip-sample separations. Adjusting the imaging height allows structural or chemically specific features to be emphasized with the same molecular probe. These findings establish design principles for chemically sensitive molecular probes, suggest practical strategies for combining structural and chemical recognition, and motivate the development of tailored molecular terminations supported by rigid covalent scaffolds.

Chemical force microscopy (CFM) pioneered chemical recognition by mapping adhesion and friction between molecularly functionalized tips and monolayers, without resolving individual atomic sites.[1,2] A crucial breakthrough toward atomic-scale chemical analysis was achieved by terminating a metallic atomic force microscopy (AFM) tip with a carbon monoxide (CO) molecule, enabling bond-resolved AFM (BR-AFM) imaging of individual organic molecules[3] and discrimination of bond orders.[4] This capability allows the observation of individual reaction steps on surfaces[5-7] and the identification of molecular structures in complex natural mixtures.[8-10] Beyond structural determination, considerable efforts have been devoted to identifying heteroatoms and functional groups through characteristic AFM contrast, its height dependence, and complementary Kelvin probe force microscopy measurements,[11-13] including the visualization of $\sigma$- and $\pi$-holes.[14,15]

The contrast in BR-AFM images arises from the interplay between Pauli repulsion, electrostatic and van der Waals interactions. The frequency shift ($\Delta f$) of the oscillating cantilever reflects the variation of the vertical tip-sample force along the oscillation trajectory. While vertical components of these forces directly contribute to the contrast, lateral components bend flexibly attached probes such as CO, resulting in contrast sharpening and geometrical distortions.[4,16] Pauli repulsion arising from the overlap of tip and sample electron densities typically dominates structural contrast at close separations.[17] Electrostatic interactions carry valuable information about molecular charge distributions, modulating the contrast and often inducing characteristic distortions.[18-20] Attractive dispersion interactions generally vary more smoothly, contributing predominantly to the attractive background contrast. Understanding the interplay between these interactions and probe relaxation allows us to uncover charge distributions within molecules[20,21] and even probe the orbital and spin configurations of transition-metal complexes.[22] Functionalized probes also enable quantitative measurements of van der Waals interactions at atomic contacts and individual hydrogen bonds.[23,24]

As the importance of BR-AFM grows, two questions naturally arise. Can alternative tip terminations provide chemical information complementary to that obtained with CO while retaining its excellent structural resolution? More generally, how do the chemical and mechanical properties of the tip termination govern the observed AFM contrast? The latter question is particularly relevant to experiments in which CO is not readily available for tip functionalization, or in which BR-AFM imaging is achieved with an unknown molecular species accidentally adsorbed at the tip apex.[25,26] Addressing these questions requires understanding the properties that make CO such an effective probe.

Early high-resolution scanning tunneling microscopy (STM) experiments involving $H_2$- and $D_2$-functionalized tips[27,28] preceded or coincided with the introduction of CO-functionalized AFM tips. Alternative terminations, including Br and Xe, also produce submolecular contrast originating from the relaxation of flexibly attached probe particles,[16,29] although bond contrast is often weaker and more distorted than with CO. Major advantages of CO are its chemical inertness and robust, reproducible tip preparation.[30,31] Its compact, cylindrically symmetric geometry exposes a single oxygen atom with a terminal electron lone pair, separating the probe from the structurally ill-defined metallic apex. Together with its negligible dipole moment, this provides a spatially localized interaction with the sample.

The lateral flexibility of the probe plays a crucial role in determining how tip-sample interactions translate into AFM contrast. At close tip-sample separations, the probe particle relaxes away from ridges in the repulsive interaction potential, which are often associated with the underlying atomic and bond structure. As the tip is scanned across such a ridge, the direction of probe relaxation can change rapidly, giving rise to sharp features in the frequency-shift image.[16] Additional electrostatic forces can bias this relaxation, shifting the apparent positions of these features relative to the underlying molecular structure. The predominantly quadrupolar character of the local electrostatic field of CO results in relatively weak electrostatic distortions compared with strongly interacting terminations such as Cl.[20,32]

While rigid $CuO_x$-terminated tips eliminate relaxation-induced distortions,[33,34] flexible probes such as CO typically provide sharper intramolecular contrast.[16] This dual role of probe flexibility poses a particular challenge for the development of chemically selective terminations, for which stronger interactions with specific chemical sites are desirable. These considerations suggest that the chemical nature of the terminal moiety and its lateral stiffness constitute two complementary design parameters for molecular AFM probes. In particular, terminations exhibiting selective non-covalent interactions with the sample (*e.g.*, hydrogen bonds) may be interesting for chemical recognition, although the resulting contrast may be compromised by severe geometrical distortions. Mechanical stabilization of such probes is therefore desirable.

Systematic experimental evaluation of alternative tip terminations is time-consuming and technically demanding, whereas AFM simulations allow the effects of tip-sample interactions and probe stiffness to be investigated independently. The probe-particle model[16,35] is particularly suited to such investigations, as it allows the use of a broad variety of potentials represented on a spatial grid. Simple pairwise Lennard-Jones and Coulomb potentials[16] can be seamlessly replaced by interaction models based on the electrostatic potential and electron-density overlap obtained from density functional theory (DFT) calculations.[35,36] Although computationally very efficient, these approaches neglect the mutual electronic response of the tip and sample and rely on empirical parameters whose calibration is difficult for alternative terminations lacking experimental benchmarks. Direct *ab initio* calculations of tip-sample interactions avoid these limitations but are computationally demanding and have therefore been applied to relatively few tip-sample combinations.[35,37] Approximate DFT approaches[38,39] account for part of the mutual electronic response while keeping part of the electron density fixed to reduce the computational cost.

In this work, we systematically investigate how the chemical and mechanical properties of molecular tip terminations govern structural resolution and chemical sensitivity in BR-AFM. Our ultimate aim is to establish design principles for molecular probes that combine structural resolution with chemical selectivity. To this end, we employ a computational workflow in which hybrid-DFT interaction energies (B3LYP-D3[40-42]) sampled on a non-uniform spatial grid adapted to the molecular geometry are interpolated by ordinary kriging[43] to construct the grid-projected force fields used directly in probe-particle AFM (PP-AFM) simulations.[35] This approach enables systematic comparison of chemically diverse molecular terminations without empirical calibration of tip-specific interaction parameters.

## Results and Discussion

We apply our computational approach to planar organic molecules using a range of molecular tip terminations, including $CO$, $CO_2$, $N_2$, $H_2CO$, $H_2O$, $HF$, $HCN$, $NH_3$, $CH_4$, $C_2H_2$ and $C_6H_6$. Where appropriate, different orientations of the same molecular termination are considered, such as the H- and N-facing configurations of HCN. Altogether, our study comprises 185 tip-sample combinations and tens of thousands of interaction-energy calculations. The selected terminations span a broad range of molecular properties relevant to AFM contrast, including the chemical nature of the terminal atom, the spatial distribution of the electron density, molecular dipole and quadrupole moments, and the geometry and orientation of the probe. Restrained electrostatic potential (RESP) atomic charges[44] and molecular dipole and quadrupole moments of the investigated terminations are provided in the Supporting Information (Table S1).

While some of these molecules may be directly adsorbed at the metallic apex through coordination bonds, similarly to CO, the investigated terminations also represent chemical moieties of larger molecules. For example, $H_2O$ is representative of hydroxyl groups, $NH_3$ of amino groups, $H_2CO$ of carbonyl groups, HCN of nitrile groups, and $C_2H_2$ of terminal alkyne groups. This approximation is motivated by the localized nature of the short-range interactions determining submolecular contrast, as supported by the similar imaging properties reported for HCN, ClCN and $CH_3CN$ terminations.[37] Nevertheless, the electrostatic properties of the terminal moiety, as well as its mechanical response to tip-sample forces, may also depend on the molecular structure to which it is attached. $CH_4$ and $C_6H_6$ were included as representative models of aliphatic and aromatic hydrocarbon contaminants that may unintentionally functionalize the tip apex.

Throughout the following discussion, dark and bright regions in the simulated AFM images correspond to more negative and more positive frequency shifts, respectively. Each image is normalized independently, so that the grayscale contrast reflects relative variations in $\Delta f$ within the image rather than absolute differences between images. Unless stated otherwise, all simulations were performed using a lateral stiffness of $k_{\text{lat}} = 0.5$ N/m, a representative value used in PP-AFM simulations of CO-functionalized tips.[16] By initially keeping the lateral stiffness constant, we aim to isolate the effects of the chemical, electrostatic and geometrical properties of the molecular terminations on AFM contrast.

For each tip-sample combination, AFM images were simulated over a range of tip-sample separations. Since chemically distinct molecular probes can enter the repulsive imaging regime at substantially different distances, comparison at a common geometrical height is not necessarily meaningful. Instead, we select the reported imaging heights according to two criteria: i) the magnitude of the negative lateral curvature of the interaction potential must locally reach or exceed the lateral stiffness of the probe, and ii) the maximum repulsive vertical force must reach at least 60 pN. The former criterion promotes relaxation-induced contrast sharpening, whereas the latter ensures that the probe approaches the sample sufficiently closely to develop repulsive contrast. The details of the height-selection procedure are described in the Methods section.

# Structural resolution and geometrical distortions: naphthalene as a reference system

For the initial comparison, we chose naphthalene as a reference aromatic hydrocarbon, allowing us to investigate the influence of different tip terminations on structural resolution and geometrical distortions in the absence of heteroatom-containing functional groups. The selected imaging heights range from 2.9 to 3.6 Å for the C-, N-, O- and F-facing probes, and from 2.1 to 2.6 Å for the H-facing probes. Among the tips shown in Figure 1b, both orientations of CO and the isoelectronic $N_2$ molecule provide sharp, well-resolved aromatic rings, although the practical realization of C-facing CO and $N_2$ terminations remains questionable. The $CO_2$ termination also resolves the aromatic framework relatively well, despite the substantially larger negative partial charge of its terminal oxygen atom compared with CO. In contrast, several of the other probes facing the sample with an electronegative atom (O, N or F) produce strongly distorted intramolecular contours, despite their pronounced sharpness. These observations suggest that the imaging properties of a molecular probe cannot be rationalized solely in terms of the chemical identity or partial charge of its terminal atom. Rather, the geometry and spatial charge distribution of the entire molecular termination need to be considered, consistent with previous findings highlighting the importance of probe symmetry.[37]

Well-resolved intramolecular contrast can also be obtained with H-terminated molecular probes (Figure 1c), particularly with the non-polar molecules $CH_4$ and $C_6H_6$, for which the two aromatic rings remain clearly recognizable. For several other H-terminated probes, the molecular outline remains apparent, but the individual aromatic rings are considerably less well resolved. These observations demonstrate that good structural resolution is not unique to CO-functionalized tips and are relevant to the interpretation of AFM images obtained with tips unintentionally functionalized by hydrocarbons.

In addition to differences in structural resolution, Figure 1 reveals systematic variations in the apparent size and shape of the molecular framework. For several probes facing the sample with an electronegative atom, particularly HCN, $NH_3$, $H_2O$ and HF, the intramolecular contours contract relative to the actual carbon framework, predominantly along the short molecular axis. For $NH_3$, $H_2O$ and HF, this contraction is sufficiently pronounced to obscure the aromatic ring structure. In contrast, the H-terminated probes generally produce an apparent expansion of the molecular framework. These opposite trends are consistent with repulsive and attractive electrostatic interactions, respectively, which bias the lateral relaxation of the probe particle. Similar electrostatically induced distortions have been observed experimentally with Cl-functionalized tips.[32] Within the harmonic approximation, the electrostatically induced lateral displacement scales with the in-plane component of the electrostatic force and inversely with the lateral stiffness of the probe.[20] The electrostatic interaction is determined by the spatial charge distributions of both the tip termination and the sample, which can be described in terms of their effective charges, dipole moments and higher multipole moments.

The influence of the spatial anisotropy of the probe is particularly evident for $C_6H_6$, for which two mutually perpendicular orientations ($\alpha$-$C_6H_6$ and $\beta$-$C_6H_6$) were investigated. Despite their identical chemical composition and terminal atomic charges, the two orientations produce different geometrical distortions, with preferential expansion along different molecular axes. We attribute this anisotropic behavior primarily to the different orientations of the quadrupolar electrostatic field of benzene relative to the sample.

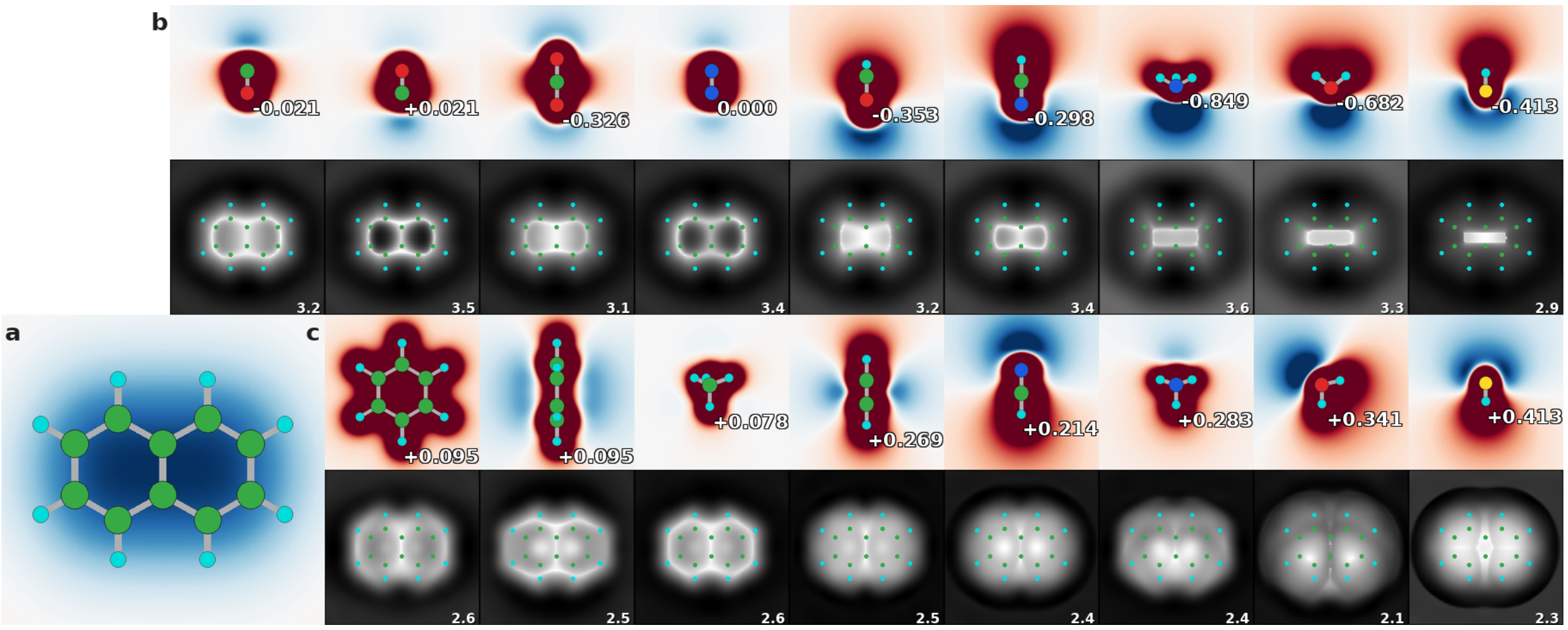

**Figure 1. Simulated AFM $\Delta f$ images of naphthalene with different molecular tip terminations.** (a) Molecular structure and electrostatic potential map of naphthalene. The electrostatic potential is computed 3 Å above the molecular plane. (b) Images obtained with C-, N-, O- and F-facing probes, including both orientations of CO. (c) Images obtained with H-facing probes, including two orientations of $C_6H_6$. The molecular structures of the tip terminations are shown together with their electrostatic potential maps evaluated in the molecular plane and the RESP partial charges (in units of the elementary charge, $e$) of the atoms facing the sample. Red and blue indicate positive and negative electrostatic potentials, respectively. The electrostatic potential maps are intended for qualitative comparison. The imaging height selected for each tip-sample combination is indicated in Å in the lower right corner of the corresponding AFM image. Each AFM image is normalized independently. Carbon, hydrogen, nitrogen, oxygen and fluorine atoms are represented in green, cyan, blue, red and yellow, respectively. The atomic positions in the molecule are reported in the AFM images with the same color code.

# Chemical sensitivity of molecular tip terminations

The preceding comparison illustrates how different molecular terminations can affect the structural contrast and apparent geometry of a relatively simple aromatic hydrocarbon. We now investigate whether the sensitivity of these probes to the local electrostatic environment of the sample can also be exploited to distinguish chemically distinct sites within a molecule. To this end, we extend our analysis to a set of 12 aromatic and heterocyclic molecules containing various N- and O-based functional groups. For this set of molecules, we consider 14 of the 17 probe configurations investigated for naphthalene, omitting $N_2$, $H_2CO$ and $CH_4$. Here, we focus on five representative samples (pyridine, 4-pyridone, nitrobenzene, uracil and guanine), while three other members of this set, the two tautomers of 7-azaindole and 1,4-dihydro-1,4,5-triazanaphthalene, are discussed separately in the following subsections. The complete set of simulated AFM images is provided in the Supporting Information (Figures S1 and S2).

Figure 2 shows simulated AFM images obtained with molecular probes facing the sample with an electronegative atom (O, N or F). In addition to the structural contrast associated with the molecular framework, the images exhibit pronounced variations in contrast in the vicinity of N- and O-containing functional groups. The influence of the local chemical environment is particularly evident when comparing pyridine and 4-pyridone. Whereas the former exhibits a bright protrusion extending outward from the pyridinic nitrogen in the direction of its lone pair, the latter exhibits dark contrast in the vicinity of the N–H group and a bright protrusion associated with the carbonyl oxygen. Similar features can be recognized in the images of uracil and guanine. These observations are consistent with repulsive interactions with electron-rich sites and attractive interactions with positively polarized hydrogen atoms.

The nitro group of nitrobenzene provides an example of competing electrostatic interactions within a single functional group. For several probes, particularly HCN, $NH_3$ and $H_2O$, the repulsive contrast expected in the vicinity of the negatively polarized oxygen atoms appears to be largely overshadowed by the pronounced attractive contrast associated with the strongly positively polarized nitrogen atom. This effect may be further enhanced by lateral probe relaxation, which tends to increase the apparent extent of attractive regions while reducing that of neighboring repulsive regions. While CO and $CO_2$ generally retain recognizable features of the molecular framework, the more strongly interacting probes often produce substantial geometrical distortions, which complicate structural assignment.

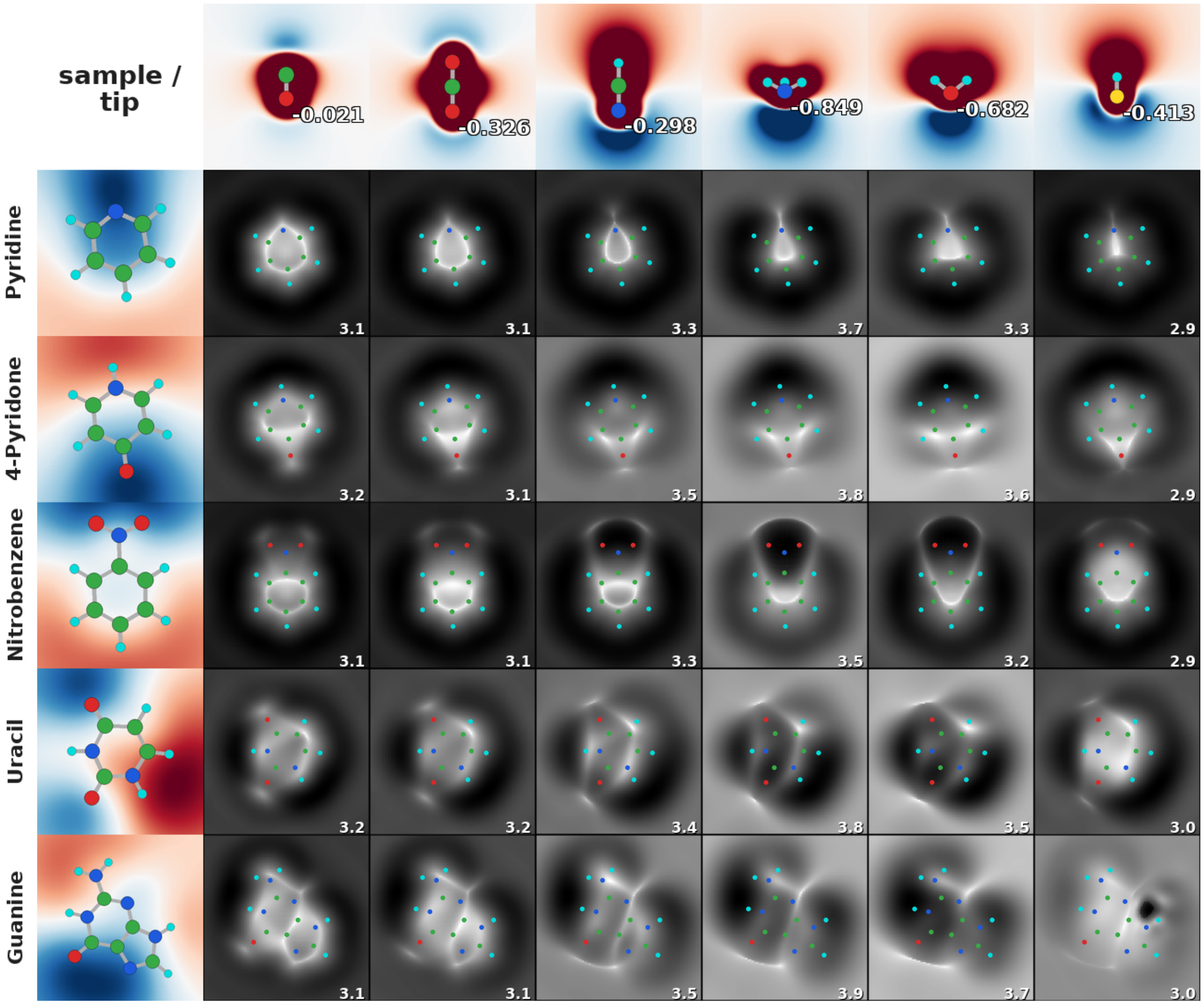

**Figure 2. Simulated AFM $\Delta f$ images of molecules containing N- and O-based functional groups obtained with O-, N- and F-facing probes.** The molecular structures and electrostatic potential maps of the sample molecules and tip terminations are shown in the leftmost column and uppermost row, respectively. The electrostatic potential of the sample molecules is computed 3 Å above the molecular plane. The imaging height selected for each tip-sample combination is indicated in Å in the lower right corner of the corresponding AFM image. The graphical conventions are the same as in Figure 1.

The H-terminated probes reveal a complementary response to the same sample molecules (Figure 3). A characteristic feature of these probes is the appearance of dark regions extending outward from pyridinic nitrogen and oxygen atoms. This behavior can be rationalized in terms of attractive interactions between the positively polarized terminal hydrogen atom and electron-rich environments associated with lone pairs, which, depending on the chemical nature of the probe, may involve hydrogen bonding. Particularly pronounced attractive contrast is observed in the vicinity of the nitro group of nitrobenzene and the two carbonyl groups of uracil. For several probes, these attractive regions are separated from the rest of the molecule by sharp contours that do not necessarily coincide with the underlying bond structure, suggesting a substantial contribution from lateral probe relaxation. Nevertheless, the characteristic dark features could serve as fingerprints of local chemical environments, particularly of hydrogen-bond acceptor sites.

Among the H-terminated probes shown in Figure 3, $C_6H_6$ provides a particularly favorable combination of recognizable intramolecular features and sensitivity to N- and O-containing functional groups. However, unlike the cylindrically symmetric CO molecule, benzene is anisotropic about the probing C–H axis. As in the case of naphthalene (Figure 1c), the differences in contrast obtained with its two orientations can be attributed, at least in part, to the different orientations of its quadrupolar electrostatic field relative to the sample. This orientation dependence should be taken into account when interpreting AFM images obtained with aromatic hydrocarbon terminations.

Taken together, Figures 2 and 3 illustrate how the chemical nature of the probe influences its sensitivity to different chemical environments of the sample. In particular, the contrast reversal observed between O-, N- and F-facing probes and those terminated by positively polarized hydrogen atoms suggests that AFM contrast can be exploited to distinguish different chemical configurations of the same heteroatom.

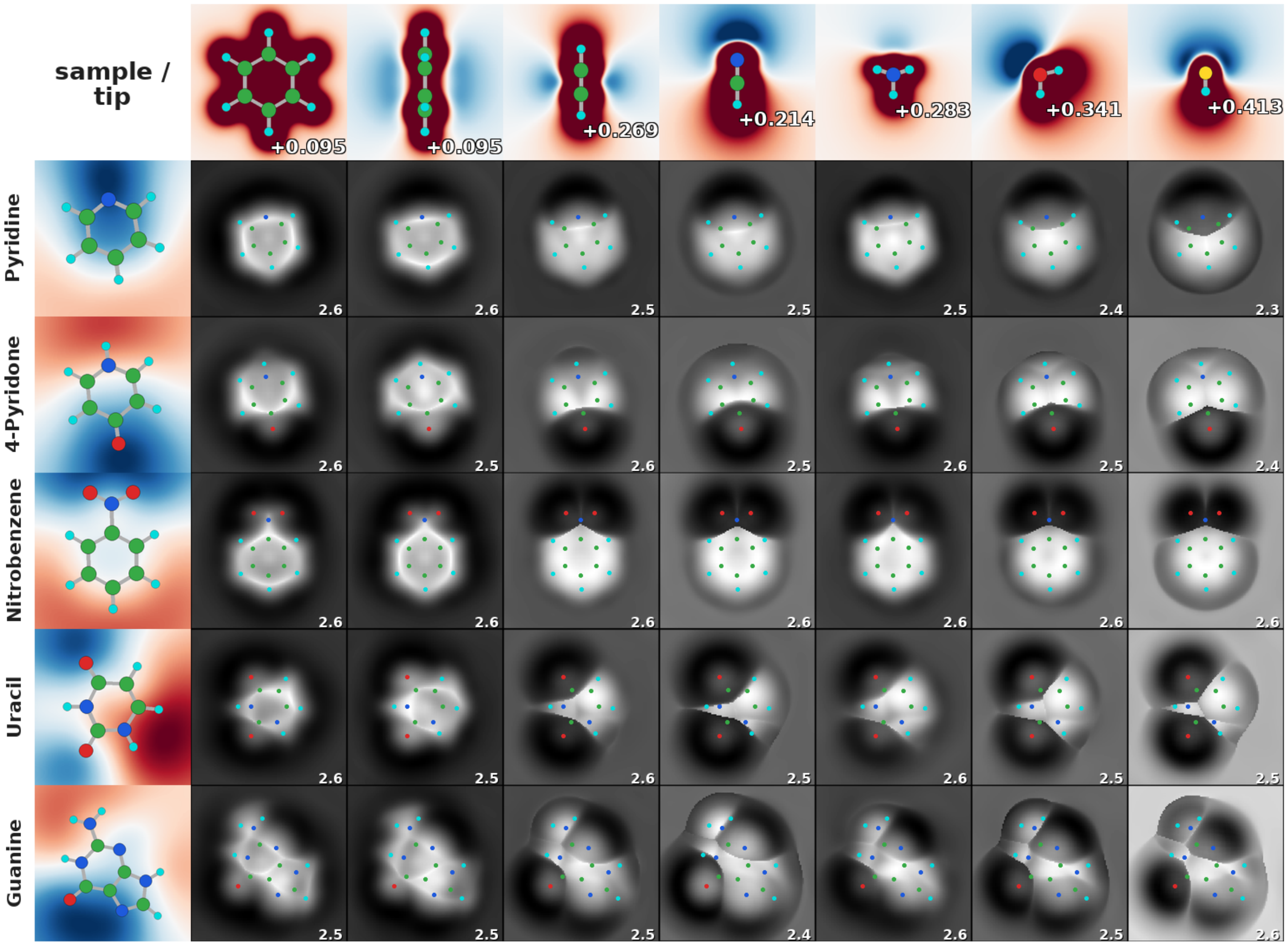

**Figure 3. Simulated AFM $\Delta f$ images of molecules containing N- and O-based functional groups obtained with H-facing probes.** The same sample molecules as in Figure 2 are investigated, and two orientations of $C_6H_6$ are included. The imaging height selected for each tip-sample combination is indicated in Å in the lower right corner of the corresponding AFM image. The graphical conventions are the same as in Figure 1.

# Molecular identification of tautomers

A noteworthy application of chemically sensitive AFM probes is the discrimination of closely related molecular structures that differ only in their local chemical environments.[45] To explore this possibility, we consider 7-azaindole and its tautomer (Figure 4), which differ in the position of a single hydrogen atom. Tautomerization interchanges the –NH– and imine-like (=N–) character of the two nitrogen sites while preserving the overall heavy-atom connectivity of the molecule.

For the O- and N-terminated probes, tautomerization results in a pronounced redistribution of contrast in the vicinity of the two nitrogen sites. In particular, the position of the dark region follows the position of the N–H group, whereas brighter contrast is observed in the vicinity of the unprotonated nitrogen. These observations can be rationalized by the interplay between attractive interactions with the positively polarized hydrogen atom and repulsive interactions with the electron-rich environment of the unprotonated nitrogen.

A complementary response is obtained with H-terminated probes, for which the pronounced dark region follows the position of the unprotonated nitrogen. This behavior is consistent with attractive interactions between the positively polarized terminal hydrogen atom of the probe and the electron-rich environment associated with the nitrogen lone pair. While CO and $CO_2$ provide sharp contours of the molecular framework, $C_6H_6$ allows a clearer distinction between the five- and six-membered rings of both tautomers while retaining chemical sensitivity to the unprotonated nitrogen site.

These results demonstrate that a suitable molecular tip termination can provide both the structural and chemical information necessary to discriminate between closely related tautomers from a single AFM image. The complete set of simulated AFM images with all investigated tip terminations is provided in the Supporting Information (Figures S3 and S4).

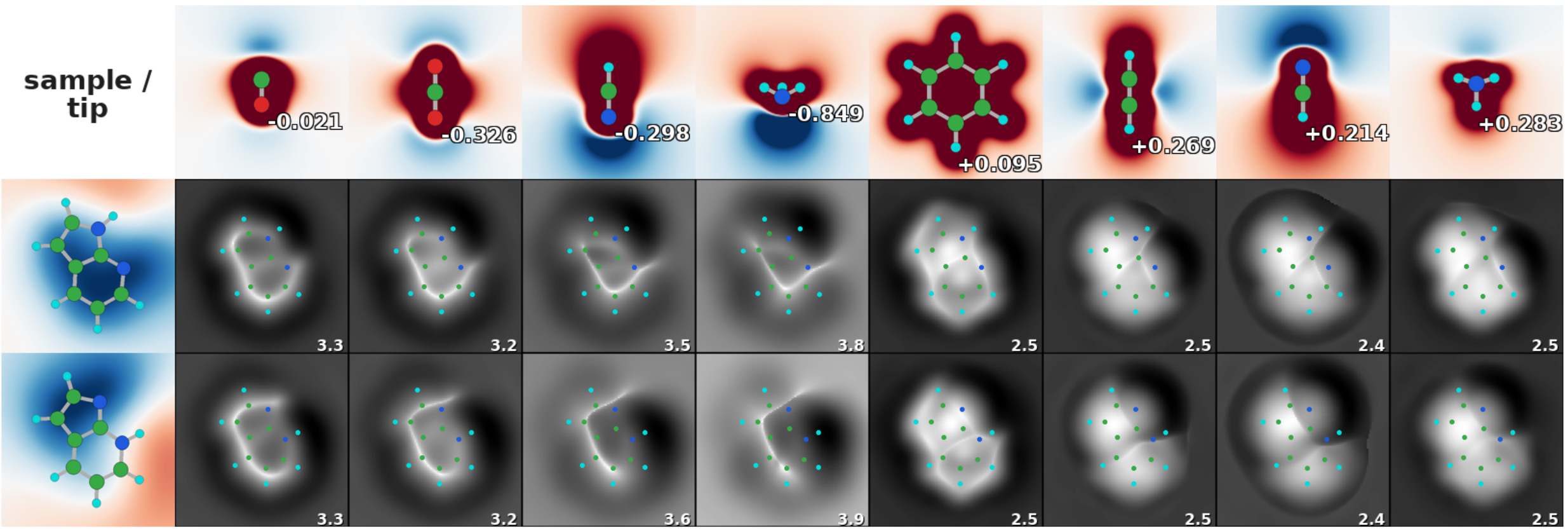

**Figure 4. Simulated AFM $\Delta f$ images of 7-azaindole and its tautomer obtained with selected O-, N- and H-facing probes.** The two rows show the images of the two tautomers, which differ in the position of a single hydrogen atom while preserving the heavy-atom connectivity. The imaging height selected for each tip-sample combination is indicated in Å in the lower right corner of the corresponding AFM image. The graphical conventions are the same as in Figure 1.

# Mechanical control of structural and chemical contrast

The preceding results illustrate how the sensitivity of molecular probes to local chemical environments can be accompanied by substantial geometrical distortions arising from lateral probe relaxation. Increasing the lateral stiffness of the probe offers a means of suppressing the mechanical response to these interactions while retaining their contribution to the AFM contrast. At the same time, the relative contributions of short-range repulsion and electrostatic interactions depend strongly on the tip-sample separation. To investigate this interplay, we compare AFM images obtained with different lateral stiffnesses and imaging heights. The advantages of mechanically rigid probes have previously been demonstrated experimentally with $CuO_x$-terminated tips, which substantially suppress relaxation-induced distortions and facilitate the interpretation of AFM contrast in terms of the underlying tip-sample interactions.[33,34,46] Their higher stability also enables BR-AFM imaging at elevated temperatures.[33,47]

In AFM experiments, images are commonly acquired at several tip-sample separations, and the height dependence of the contrast can itself provide valuable information about the molecular structure and chemical composition.[12,48-51] Imaging at larger tip-sample separations can also exploit weak higher-order electrostatic interactions, as demonstrated for weakly perturbative AFM imaging of water clusters with CO-functionalized tips.[32] Although the absolute tip-sample separation is generally not known directly, relative changes in height are well controlled. Our simulations therefore not only address probe design, but also the practical question of how a chemically sensitive probe may be operated to extract structural and chemical information at different imaging heights.

To investigate the effect of mechanical stabilization, we repeated the AFM simulations at two higher lateral stiffnesses ($k_{\mathrm{lat}}$ = 2 and 8 N/m), chosen on the basis of calculated lateral stiffnesses of representative functional groups covalently attached to a rigid molecular scaffold, as discussed below.

We first examine the AFM images of naphthalene obtained at different lateral stiffnesses, with the imaging height selected individually according to the criteria described above (Figure 5a). For probes that already provide relatively faithful structural contrast at $k_{\mathrm{lat}}$ = 0.5 N/m, such as CO and $CO_2$, increasing the lateral stiffness mainly reduces the sharpness of the intramolecular contours. In contrast, for more strongly interacting probes, such as N-facing HCN and $NH_3$, increasing the lateral stiffness clearly suppresses the pronounced contraction and distortion of the apparent molecular framework observed at low stiffness. These observations are consistent with the predominantly mechanical origin of the severe geometrical distortions produced by several strongly interacting probes and illustrate how such distortions can be substantially reduced by mechanical stabilization.

For the H-facing probes, increasing the lateral stiffness to 2 N/m and reducing the imaging height leads to a pronounced improvement in intramolecular resolution, particularly for $C_2H_2$, HCN and $NH_3$, for which the two aromatic rings become clearly recognizable. The apparent expansion of the molecular framework observed at low lateral stiffness is also reduced. Upon further increasing the lateral stiffness to 8 N/m, the contrast becomes increasingly similar across the investigated terminations, with features more closely following individual atomic positions rather than forming sharp bond contours.

We next consider 1,4-dihydro-1,4,5-triazanaphthalene, which combines chemically distinct nitrogen environments with an aromatic framework and a localized C=C double bond (Figure 5b). The upper three rows show representative images obtained at $k_{\text{lat}}$ = 0.5, 2 and 8 N/m at different imaging heights, illustrating how the character of the contrast evolves upon tip approach for probes with different mechanical stiffness. The two lower rows show additional images for $k_{\text{lat}}$ = 2 and 8 N/m at the same imaging height as for $k_{\text{lat}}$ = 0.5 N/m, allowing the mechanical effect of increased stiffness to be distinguished from the effect of reduced tip-sample separation. While Figure 5 illustrates selected imaging conditions, a more comprehensive set of simulated AFM images at lateral stiffnesses of 2 and 8 N/m, including intermediate imaging heights and additional tip terminations, is provided in the Supporting Information for both naphthalene (Figures S5-S8) and 1,4-dihydro-1,4,5-triazanaphthalene (Figures S9-S12).

At $k_{\text{lat}}$ = 2 N/m, reducing the imaging height according to our selection criteria improves the representation of the molecular framework for several probes, while some of the contrast associated with chemically distinct nitrogen environments remains recognizable. Upon further increasing the lateral stiffness to 8 N/m and reducing the imaging height accordingly, the images obtained with chemically different terminations become remarkably similar. At these small tip-sample separations, short-range Pauli repulsion is expected to dominate the contrast, which primarily reflects the atomic and bond structure of the molecule, with little sensitivity to the local chemical character of the nitrogen sites.

A markedly different behavior is observed when the imaging height is kept constant while increasing the lateral stiffness (lower two rows of Figure 5b). Although the intramolecular features become less sharp, characteristic differences in contrast between chemically distinct sites remain apparent. In particular, the pyridinic nitrogen is clearly recognizable for several H-facing probes, whereas contrast associated with the N–H groups is particularly evident for the O- and N-facing probes. Interestingly, the differences between the images obtained at 2 and 8 N/m are relatively small under these conditions, suggesting that moderate mechanical stabilization is already sufficient to suppress much of the detrimental lateral relaxation.

Another noteworthy feature in the images obtained with O- and N-facing probes is the pronounced bright contrast associated with the localized C=C double bond. This feature persists upon increasing the lateral stiffness at constant imaging height, despite the overall loss of contrast sharpening. Its spatial correspondence with the double bond and its relatively weak dependence on lateral stiffness suggest that it originates predominantly from the intrinsic tip-sample interaction, potentially reflecting enhanced Pauli repulsion associated with the localized electron density of the double bond.

Taken together, these results suggest a two-step strategy for exploiting chemically sensitive molecular probes. First, mechanical stabilization of strongly interacting terminal groups suppresses detrimental relaxation-induced geometrical distortions. Second, the imaging height can be adjusted to emphasize either the molecular framework or chemically specific features. Rather than relying on different tip terminations to obtain complementary information, acquiring AFM images at different heights thus offers a practical route to combining structural and chemical recognition with the same molecular probe.

The possibility of exploiting both mechanical stabilization and imaging-height dependence motivates the development of molecular probes in which the chemically active terminal group is incorporated into a mechanically rigid scaffold. The lateral stiffness achievable with small molecules attached to metallic tips through a single coordination bond may be limited by the compliance of the molecule-tip junction. Alternative strategies for increasing the lateral stiffness include (i) covalent functionalization of silicon or diamond tips and (ii) the design of molecular probes incorporating rigid multipodal anchoring groups. Rigid tripodal molecules incorporating adamantane scaffolds and thiolate anchoring groups have previously been developed for applications in molecular recognition, electronics and photonics,[52] including the design of photoswitchable molecular probes for noncontact AFM.[53] However, to the best of our knowledge, such molecular architectures have not yet been employed as tip terminations for BR-AFM imaging. Recently published nanofabrication methods[54] also demonstrate the possibility of highly controllable preparation of alkenyl moieties with well-defined orientations perpendicular to a silicon surface.

To estimate the lateral stiffnesses achievable with mechanically stabilized molecular probes, we calculated the lateral stiffnesses of ethynyl and nitrile groups covalently attached to methyl and adamantane scaffolds, obtaining values of approximately 2.6-3.0 and 7.3-7.9 N/m, respectively (see Methods). These estimates motivated the choice of the higher lateral stiffness values investigated in Figure 5. Although the effective stiffness of an experimentally realized probe will also depend on the mechanical properties of the scaffold and its attachment to the tip, our results support the feasibility of designing molecular architectures that combine chemically sensitive terminal groups with the mechanical rigidity required for geometrically faithful AFM imaging.

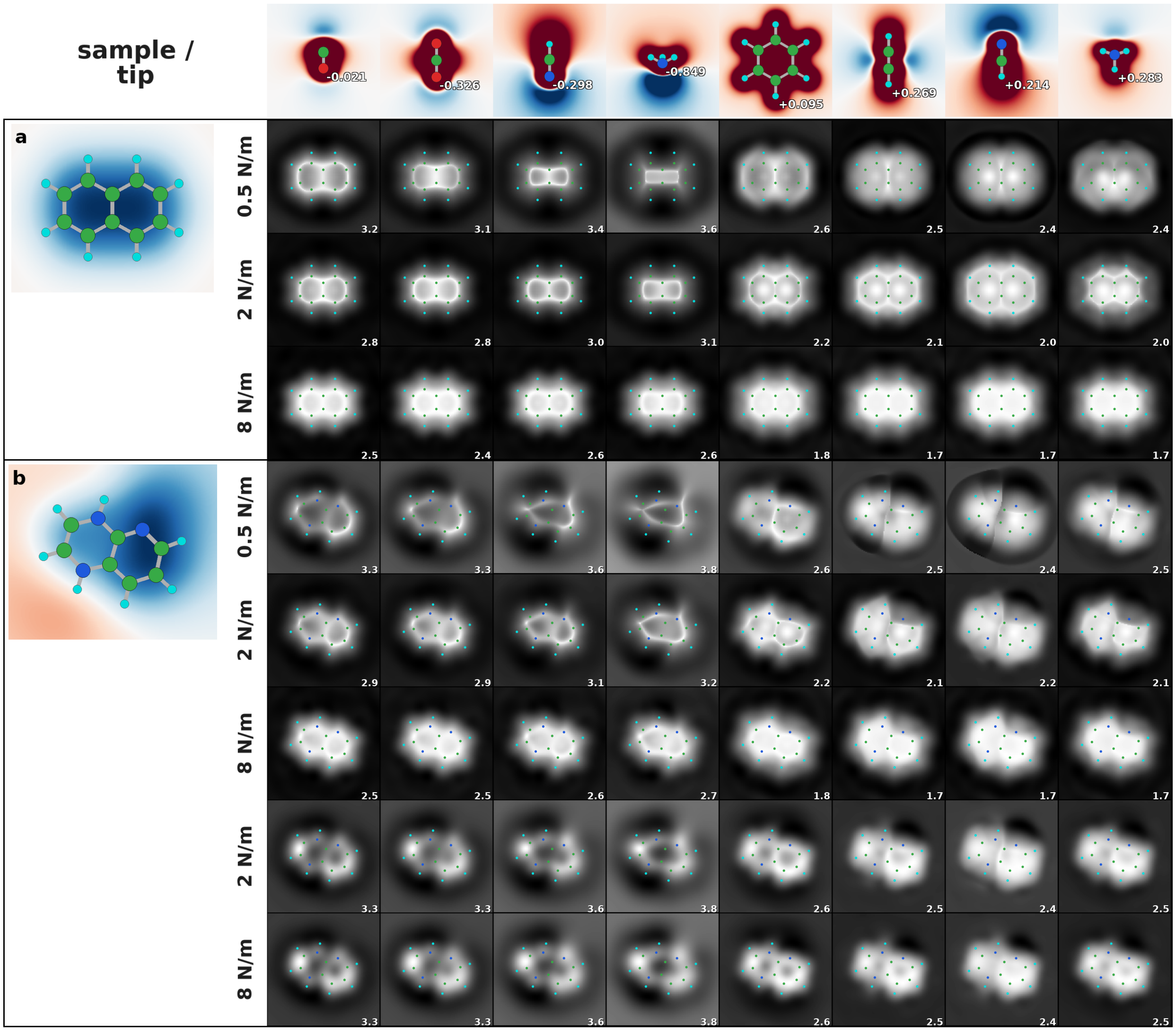

**Figure 5. Effect of lateral probe stiffness and imaging height on simulated AFM $\Delta f$ images of naphthalene and 1,4-dihydro-1,4,5-triazanaphthalene.** (a) Images of naphthalene obtained with selected molecular tip terminations at lateral stiffnesses of 0.5, 2 and 8 N/m. The imaging heights were selected individually for each tip termination and lateral stiffness according to the criteria described in the Methods. (b) Images of 1,4-dihydro-1,4,5-triazanaphthalene. The upper three rows show images obtained using the same height-selection procedure as in (a). In the lower two rows, the lateral stiffness is increased to 2 and 8 N/m while the imaging height for each tip

termination is kept at the value selected for 0.5 N/m, thereby isolating the effect of lateral stiffness. The imaging heights are indicated in Å in the lower right corner of the individual images. The graphical conventions are the same as in Figure 1.

## Conclusions

We systematically investigated the influence of the chemical and mechanical properties of molecular tip terminations on bond-resolved AFM contrast, with the aim of facilitating the interpretation of images obtained with alternative or unknown tip terminations and establishing design principles for novel molecular probes. To enable predictions without empirical calibration of tip-specific interaction parameters, we employed a computational approach combining grid-projected force fields derived directly from DFT interaction energies with probe-particle simulations.

Our results underline the exceptional imaging properties of CO while also demonstrating that good structural resolution is not unique to CO-functionalized tips. AFM contrast depends not only on the chemical identity and partial charge of the terminal atom but also on the geometry and spatial charge distribution of the entire molecular termination. The sensitivity of molecular probes to electron-rich and electron-depleted sites provides a means of distinguishing not only different heteroatoms but also different chemical environments of the same element, as demonstrated for the investigated tautomers. Of particular relevance to the interpretation of AFM images obtained with unintentionally functionalized tips is the relatively good structural resolution provided by methane and benzene, which serve as representative models of aliphatic and aromatic hydrocarbon contaminants.

For strongly interacting molecular terminations, such as HCN and $C_2H_2$, electrostatic interactions provide high sensitivity to heteroatoms and electron lone pairs in the sample but also induce substantial geometrical distortions through lateral probe relaxation. Increasing the lateral stiffness of these probes can suppress such distortions without necessarily compromising their chemical sensitivity. Furthermore, the imaging height provides an additional means of controlling the information content of the AFM images, as complementary structural and chemical information can be obtained with the same molecular probe by adjusting the imaging height. The calculated lateral stiffnesses of ethynyl and nitrile groups covalently attached to a rigid molecular scaffold suggest that the mechanical properties required for such an imaging strategy may be achievable through the design of suitable molecular architectures.

Overall, our results identify the chemical nature of the probing moiety and the mechanical properties of its supporting structure as two complementary design parameters for novel molecular AFM probes, while highlighting the role of imaging height in exploiting their structural and chemical sensitivity.

# Methods

## Molecular structures and DFT calculations

The molecular structures of the samples and tip terminations were constructed using Avogadro[55] and initially optimized using the Universal Force Field (UFF).[56] Subsequent geometry optimizations and calculations of tip-sample interaction energies were performed at the B3LYP-D3[40-42] level of theory with the cc-pVDZ basis set[57] using the Psi4 quantum chemistry package.[58] Basis-set superposition error (BSSE) in the calculated interaction energies was corrected using the counterpoise (CP) method.[59]

All sample molecules were constrained to be planar during geometry optimization and subsequently positioned in the $xy$-plane. The molecular tip terminations were oriented with the selected probing atom (C, N, O, F or H) directed toward the sample. The DFT calculations considered isolated molecular tip-sample pairs, without explicitly including the metallic tip or the substrate supporting the sample molecule. This approximation allows the intrinsic interaction properties of the molecular terminations to be compared independently of the supporting tip structure, although the latter may modify the electrostatic properties of an experimentally realized probe.[60] The internal geometries and orientations of both the sample and tip molecules were kept fixed throughout the DFT interaction-energy calculations. Where appropriate, different orientations of the same molecular termination were considered. For example, HCN was investigated with either its nitrogen or hydrogen atom facing the sample, whereas $C_6H_6$ was investigated in two orientations differing by a 90° rotation about the probing C–H axis ($\alpha$-$C_6H_6$ and $\beta$-$C_6H_6$) to assess the influence of the orientation of its anisotropic charge distribution on AFM contrast.

## Spatial sampling of tip-sample interactions

To reduce the computational cost of constructing the tip-sample interaction potential, the DFT interaction energies were evaluated at non-uniformly distributed lateral sampling points ($x_i$, $y_i$), as illustrated in Figure 6a. The sampling grids used for the individual sample molecules are shown in Figure S13 of the Supporting Information. The sampling density is highest above atoms, bonds and ring centers, where the interaction potential is expected to vary most rapidly, and progressively decreases at larger lateral distances from the molecule. At each lateral sampling point, the tip-sample separation $z$, defined as the vertical distance between the nucleus of the probing atom and the molecular plane of the sample, was varied from 1.6 to 6.0 Å with a uniform spacing of 0.1 Å. This sampling strategy substantially reduces the number of DFT calculations compared with direct evaluation of the interaction energies on the dense, uniform grid required for subsequent PP-AFM simulations.

## Interpolation and force-field construction

The discretely sampled DFT interaction energies were interpolated in the $xy$-plane independently at each sampled height $z_j$ using ordinary kriging.[43] This interpolation estimates the interaction energy at an arbitrary lateral position from the energies calculated at the surrounding sampling points, accounting for their spatial covariance. For each fixed height $z_j$, the interpolated interaction energy $E_j$ at position $(x,y)$ was expressed as

$$E_j(\mathbf{r}) = \mu_j + \sum_{i=1}^{N} c_{ij} \, C(\|\mathbf{r} - \mathbf{r}_i\|) \tag{1}$$

where $\mathbf{r} = (x,y)$ is the lateral position at which the interaction energy is evaluated, $\mathbf{r}_i = (x_i,y_i)$ denotes the positions of the $N$ DFT sampling points, $\mu_j$ and $c_{ij}$ are the kriging coefficients determined independently at each height $z_j$, and $C(r)$ is the covariance function. In this work, we employed the compactly supported Wendland $C^2$ covariance function[61] with a fixed support radius of $R = 8$ Å and zero nugget regularization. Only sampling points within the support radius contributed to the local interpolation.

The interpolated interaction energies were subsequently evaluated on a uniform lateral grid with a spacing of 0.1 Å at each sampled height $z_j$. Since the original sampling along the $z$-direction already employed the same spacing, this procedure yielded a uniform three-dimensional Cartesian grid of interaction energies with a voxel spacing of 0.1 Å in all three spatial directions. The corresponding force components were obtained from the spatial derivatives of the interaction energy using central finite differences. The resulting force field was stored in the grid-projected force field[35,62] representation for subsequent PP-AFM simulations.

$$\mathbf{F}(x,y,z) = -\nabla E(x,y,z) \tag{2}$$

# PP-AFM simulations

The DFT-derived grid force field[62] was used within the PP-AFM framework,[35] replacing the conventional parametrized tip-sample interaction potentials while retaining the standard probe-particle relaxation procedure. At each position of the rigid tip base, the probe particle was relaxed within this force field using the Fast Inertial Relaxation Engine (FIRE) algorithm.[63] All the relaxation parameters and convergence criteria were kept at the default values implemented in the PP-AFM code. The vertical force component $F_z$ obtained after probe relaxation was subsequently used to calculate the frequency shift $\Delta f$ of the oscillating cantilever according to the formalism of Giessibl[64] with a cantilever oscillation amplitude of 0.5 Å. The resulting spatial distribution of $\Delta f$ at a given imaging height constitutes the simulated AFM image. Probe relaxation is modeled as the displacement of an effective probe particle within the interaction potential calculated for a fixed molecular geometry and orientation. Unless stated otherwise, the simulations were performed using a lateral stiffness of $k_{\text{lat}} = 0.5$ N/m. To investigate the influence of the mechanical response of the probe independently of the tip-sample interaction potential, additional simulations were performed at $k_{\text{lat}} = 2$ and 8 N/m using the same DFT-derived force fields.

The imaging height was selected individually for each tip-sample combination on the basis of the lateral curvature of the interaction potential and the vertical tip-sample force. At each height $z$, we evaluated the maximum magnitude of the negative lateral curvature of the interaction potential over the scan plane, denoted $k_{\text{surf}}(z)$. When $k_{\text{surf}}(z)$ reaches the lateral stiffness of the probe, $k_{\text{lat}}$, pronounced nonlinear lateral relaxation and the associated contrast sharpening can occur. However, negative lateral curvature may also originate from electrostatic interactions at larger tip-sample separations, where short-range repulsion is still weak. We therefore imposed an additional condition that the maximum repulsive vertical force over the scan plane reaches at least 60 pN. This threshold was found to provide suitable imaging conditions for the investigated molecular systems. Together, these two criteria provide a consistent basis for selecting imaging heights for chemically and mechanically distinct molecular probes.

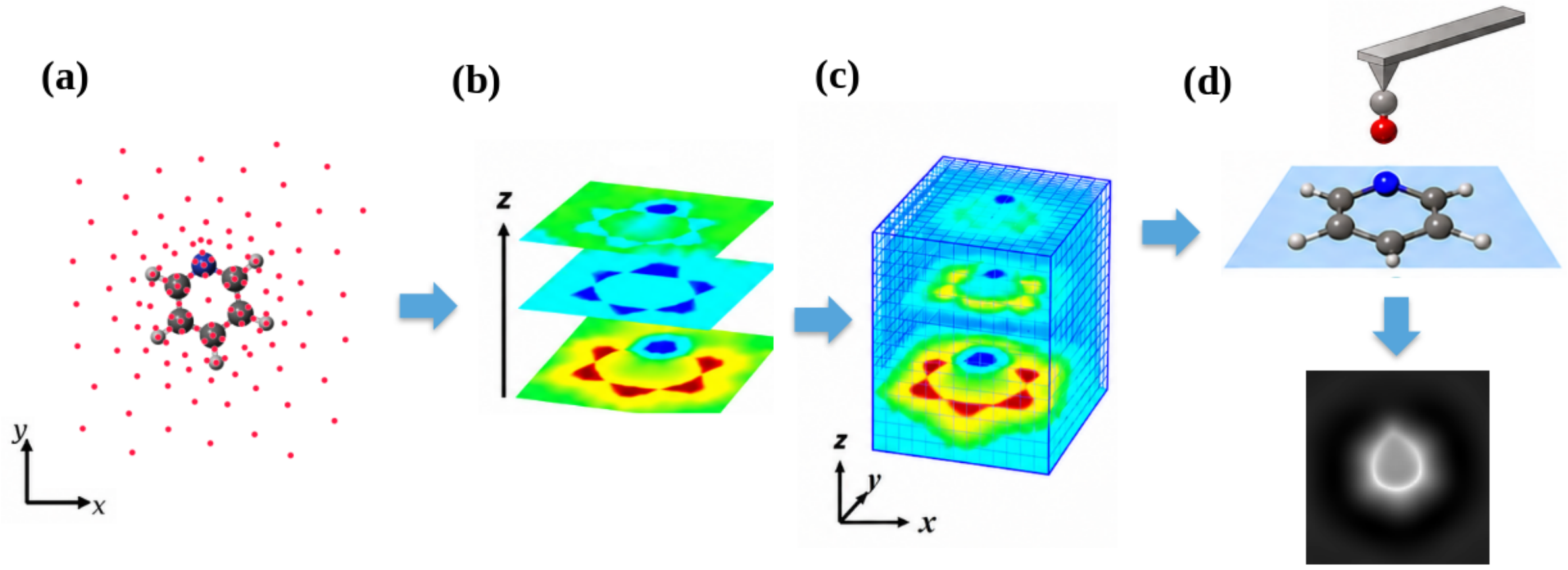

**Figure 6. Schematic of the computational workflow used to construct DFT-derived force fields for PP-AFM simulations.** (a) Tip-sample interaction energies are calculated at non-uniformly distributed lateral sampling points ($x_i$, $y_i$) and uniformly spaced heights $z_j$. (b) At each sampled height, the interaction energies are interpolated independently in the $xy$-plane using ordinary kriging. (c) The interpolated energies are evaluated on a uniform three-dimensional Cartesian grid and numerically differentiated to obtain the corresponding force field, stored in the grid-projected force field representation. (d) PP-AFM simulations are performed using the DFT-derived force field to account for lateral probe relaxation and calculate the vertical tip-sample force, which is subsequently converted into the frequency shift $\Delta f$.

The computational cost of the workflow is dominated by the DFT interaction-energy calculations, which typically require approximately $10^2$-$10^3$ CPU hours per tip-sample combination, depending on the size of the system. In comparison, kriging interpolation and construction of the grid-projected force field require a few CPU minutes per tip-sample combination. Once the force field has been generated, PP-AFM simulations for a given lateral stiffness require only seconds to tens of seconds. Consequently, the influence of parameters such as lateral stiffness, imaging height and oscillation amplitude can be investigated at negligible computational cost compared with the calculation of the underlying interaction potential.

The scripts used to generate the lateral sampling points, construct the grid-projected force field from the interpolated DFT interaction energies, and perform PP-AFM simulations, together with detailed instructions for reproducing the computational workflow, are publicly available in the PP-AFM GitHub repository.[65] The associated computational data are available through Zenodo.[66]

# Estimation of lateral stiffness of covalently attached molecular probes

To estimate the lateral stiffness achievable with covalently attached molecular probes, we calculated relaxed bending energy profiles for ethynyl (–C≡C–H) and nitrile (–C≡N) groups attached to methyl and adamantane scaffolds. The methyl group or the lower 15 atoms of the adamantane cage were held fixed, while the terminal H or N atom, respectively, was displaced laterally by $\Delta x$ from -0.6 to +0.6 Å in steps of 0.05 Å. Apart from the fixed scaffold atoms and the imposed lateral displacement of the terminal atom, all remaining degrees of freedom were allowed to relax at each displacement. Calculations for the adamantane-supported groups were performed using the DFTB3 method with the 3ob-3-1 parameter set[67] as implemented in DFTB+,[68] whereas the methyl-anchored models were treated at the B3LYP/def2-SVP level of theory[40,41,69] using PySCF.[70]

The effective lateral stiffness was extracted by fitting the relaxed energy profile to a quadratic expression, $\Delta E \approx ½ \, k_{\text{lat}} \, (\Delta x)^2$, over the range $|\Delta x| \leq 0.4$ Å. For the adamantane-supported ethynyl and nitrile groups, the resulting lateral stiffnesses were 2.57 and 7.32 N/m, respectively. Comparable values of 2.99 and 7.87 N/m, respectively, were obtained for the methyl-anchored groups at the B3LYP/def2-SVP level.

## ASSOCIATED CONTENT

The following file is available free of charge.

RESP partial charges and molecular dipole and quadrupole moments; additional simulated AFM frequency-shift images; dependence of AFM contrast on lateral probe stiffness and imaging height; and molecular geometry-adapted sampling grids (PDF file).

## AUTHOR INFORMATION

### Corresponding Author

* hapala@fzu.cz

### Author Contributions

The manuscript was written through contributions of all authors. All authors have given approval to the final version of the manuscript.

### Funding Sources

Czech Science Foundation, project 22-06008M.

# ACKNOWLEDGMENT

Financial support by the Czech Science Foundation, project 22-06008M, is gratefully acknowledged. This work was supported by the Ministry of Education, Youth and Sports of the Czech Republic through the e-INFRA CZ (ID:90254).

# REFERENCES

1. Frisbie, C. D.; Rozsnyai, L. F.; Noy, A.; Wrighton, M. S.; Lieber, C. M. Functional Group Imaging by Chemical Force Microscopy. *Science* **1994**, *265*, 2071–2074. DOI: 10.1126/science.265.5181.2071

2. Noy, A.; Frisbie, C. D.; Rozsnyai, L. F.; Wrighton, M. S.; Lieber, C. M. Chemical Force Microscopy: Exploiting Chemically-Modified Tips To Quantify Adhesion, Friction, and Functional Group Distributions in Molecular Assemblies. *J. Am. Chem. Soc.* **1995**, *117*, 7943–7951. DOI: 10.1021/ja00135a012

3. Gross, L.; Mohn, F.; Moll, N.; Liljeroth, P.; Meyer, G. The Chemical Structure of a Molecule Resolved by Atomic Force Microscopy. *Science* **2009**, *325*, 1110–1114. DOI: 10.1126/science.1176210

4. Gross, L.; Mohn, F.; Moll, N.; Schuler, B.; Criado, A.; Guitián, E.; Peña, D.; Gourdon, A.; Meyer, G. Bond-Order Discrimination by Atomic Force Microscopy. *Science* **2012**, *337*, 1326–1329. DOI: 10.1126/science.1225621

5. de Oteyza, D. G.; Gorman, P.; Chen, Y.-C.; Wickenburg, S.; Riss, A.; Mowbray, D. J.; Etkin, G.; Pedramrazi, Z.; Tsai, H.-Z.; Rubio, A.; Crommie, M. F.; Fischer, F. R. Direct

Imaging of Covalent Bond Structure in Single-Molecule Chemical Reactions. *Science* **2013**, *340*, 1434–1437. DOI: 10.1126/science.1238187

6. Riss, A.; Pérez Paz, A.; Wickenburg, S.; Tsai, H.-Z.; de Oteyza, D. G.; Bradley, A. J.; Ugeda, M. M.; Gorman, P.; Jung, H. S.; Crommie, M. F.; Rubio, A.; Fischer, F. R. Imaging Single-Molecule Reaction Intermediates Stabilized by Surface Dissipation and Entropy. *Nat. Chem.* **2016**, *8*, 678–683. DOI: 10.1038/nchem.2506

7. Schuler, B.; Fatayer, S.; Mohn, F.; Moll, N.; Pavliček, N.; Meyer, G.; Peña, D.; Gross, L. Reversible Bergman Cyclization by Atomic Manipulation. *Nat. Chem.* **2016**, *8*, 220–224. DOI: 10.1038/nchem.2438

8. Schuler, B.; Meyer, G.; Peña, D.; Mullins, O. C.; Gross, L. Unraveling the Molecular Structures of Asphaltenes by Atomic Force Microscopy. *J. Am. Chem. Soc.* **2015**, *137*, 9870–9876. DOI: 10.1021/jacs.5b04056

9. Fatayer, S.; Coppola, A. I.; Schulz, F.; Walker, B. D.; Broek, T. A.; Meyer, G.; Druffel, E. R. M.; McCarthy, M.; Gross, L. Direct Visualization of Individual Aromatic Compound Structures in Low Molecular Weight Marine Dissolved Organic Carbon. *Geophys. Res. Lett.* **2018**, *45*, 5590–5598. DOI: 10.1029/2018GL077457

10. Kaiser, K.; Schulz, F.; Maillard, J. F.; Hermann, F.; Pozo, I.; Peña, D.; Cleaves, H. J., II; Burton, A. S.; Danger, G.; Afonso, C.; Sandford, S.; Gross, L. Visualization and Identification of Single Meteoritic Organic Molecules by Atomic Force Microscopy. *Meteorit. Planet. Sci.* **2022**, *57*, 644–656. DOI: 10.1111/maps.13784

11. Schulz, F.; Ritala, J.; Krejčí, O.; Seitsonen, A. P.; Foster, A. S.; Liljeroth, P. Elemental Identification by Combining Atomic Force Microscopy and Kelvin Probe Force Microscopy. *ACS Nano* **2018**, *12*, 5274–5283. DOI: 10.1021/acsnano.7b08997

12. Zahl, P.; Zhang, Y. Guide for Atomic Force Microscopy Image Analysis To Discriminate Heteroatoms in Aromatic Molecules. *Energy Fuels* **2019**, *33*, 4775–4780. DOI: 10.1021/acs.energyfuels.9b00165

13. Fan, D.; Chelikowsky, J. R. Atomic Fingerprinting of Heteroatoms Using Noncontact Atomic Force Microscopy. *Small* **2021**, *17*, 2102977. DOI: 10.1002/smll.202102977

14. Mallada, B.; Gallardo, A.; Lamanec, M.; de la Torre, B.; Špirko, V.; Hobza, P.; Jelínek, P. Real-Space Imaging of Anisotropic Charge of σ-Hole by Means of Kelvin Probe Force Microscopy. *Science* **2021**, *374*, 863–867. DOI: 10.1126/science.abk1479

15. Mallada, B.; Ondráček, M.; Lamanec, M.; Gallardo, A.; Jiménez-Martín, A.; de la Torre, B.; Hobza, P.; Jelínek, P. Visualization of π-Hole in Molecules by Means of Kelvin Probe Force Microscopy. *Nat. Commun.* **2023**, *14*, 4954. DOI: 10.1038/s41467-023-40593-3

16. Hapala, P.; Kichin, G.; Wagner, C.; Tautz, F. S.; Temirov, R.; Jelínek, P. Mechanism of High-Resolution STM/AFM Imaging with Functionalized Tips. *Phys. Rev. B* **2014**, *90*, 085421. DOI: 10.1103/PhysRevB.90.085421

17. Moll, N.; Gross, L.; Mohn, F.; Curioni, A.; Meyer, G. A Simple Model of Molecular Imaging with Noncontact Atomic Force Microscopy. *New J. Phys.* **2012**, *14*, 083023. DOI: 10.1088/1367-2630/14/8/083023

18. Hapala, P.; Temirov, R.; Tautz, F. S.; Jelínek, P. Origin of High-Resolution IETS-STM Images of Organic Molecules with Functionalized Tips. *Phys. Rev. Lett.* **2014**, *113*, 226101. DOI: 10.1103/PhysRevLett.113.226101

19. van der Lit, J.; Di Cicco, F.; Hapala, P.; Jelínek, P.; Swart, I. Submolecular Resolution Imaging of Molecules by Atomic Force Microscopy: The Influence of the Electrostatic Force. *Phys. Rev. Lett.* **2016**, *116*, 096102. DOI: 10.1103/PhysRevLett.116.096102

20. Hapala, P.; Švec, M.; Stetsovych, O.; van der Heijden, N. J.; Ondráček, M.; van der Lit, J.; Mutombo, P.; Swart, I.; Jelínek, P. Mapping the Electrostatic Force Field of Single Molecules from High-Resolution Scanning Probe Images. *Nat. Commun.* **2016**, *7*, 11560. DOI: 10.1038/ncomms11560

21. Mohn, F.; Gross, L.; Moll, N.; Meyer, G. Imaging the Charge Distribution within a Single Molecule. *Nat. Nanotechnol.* **2012**, *7*, 227–231. DOI: 10.1038/nnano.2012.20

22. de la Torre, B.; Švec, M.; Hapala, P.; Redondo, J.; Krejčí, O.; Lo, R.; Manna, D.; Sarmah, A.; Nachtigallová, D.; Tuček, J.; Błoński, P.; Otyepka, M.; Zbořil, R.; Hobza, P.; Jelínek, P. Non-Covalent Control of Spin-State in Metal-Organic Complex by Positioning on N-Doped Graphene. *Nat. Commun.* **2018**, *9*, 2831. DOI: 10.1038/s41467-018-05163-y

23. Kawai, S.; Foster, A. S.; Björkman, T.; Nowakowska, S.; Björk, J.; Federici Canova, F.; Gade, L. H.; Jung, T. A.; Meyer, E. Van der Waals Interactions and the Limits of Isolated Atom Models at Interfaces. *Nat. Commun.* **2016**, *7*, 11559. DOI: 10.1038/ncomms11559

24. Kawai, S.; Nishiuchi, T.; Kodama, T.; Spijker, P.; Pawlak, R.; Meier, T.; Tracey, J.; Kubo, T.; Meyer, E.; Foster, A. S. Direct Quantitative Measurement of the C=O···H–C Bond by Atomic Force Microscopy. *Sci. Adv.* **2017**, *3*, e1603258. DOI: 10.1126/sciadv.1603258

25. Sweetman, A.; Jarvis, S. P.; Rahe, P.; Champness, N. R.; Kantorovich, L.; Moriarty, P. Intramolecular Bonds Resolved on a Semiconductor Surface. *Phys. Rev. B* **2014**, *90*, 165425. DOI: 10.1103/PhysRevB.90.165425

26. Sang, H.; Jarvis, S. P.; Zhou, Z.; Sharp, P.; Moriarty, P.; Wang, J.; Wang, Y.; Kantorovich, L. Identifying Tips for Intramolecular NC-AFM Imaging via *in Situ* Fingerprinting. *Sci. Rep.* **2014**, *4*, 6678. DOI: 10.1038/srep06678

27. Temirov, R.; Soubatch, S.; Neucheva, O.; Lassise, A. C.; Tautz, F. S. A Novel Method Achieving Ultra-High Geometrical Resolution in Scanning Tunnelling Microscopy. *New J. Phys.* **2008**, *10*, 053012. DOI: 10.1088/1367-2630/10/5/053012

28. Weiss, C.; Wagner, C.; Kleimann, C.; Rohlfing, M.; Tautz, F. S.; Temirov, R. Imaging Pauli Repulsion in Scanning Tunneling Microscopy. *Phys. Rev. Lett.* **2010**, *105*, 086103. DOI: 10.1103/PhysRevLett.105.086103

29. Mohn, F.; Schuler, B.; Gross, L.; Meyer, G. Different Tips for High-Resolution Atomic Force Microscopy and Scanning Tunneling Microscopy of Single Molecules. *Appl. Phys. Lett.* **2013**, *102*, 073109. DOI: 10.1063/1.4793200

30. Jarvis, S. P. Resolving Intra- and Inter-Molecular Structure with Non-Contact Atomic Force Microscopy. *Int. J. Mol. Sci.* **2015**, *16*, 19936–19959. DOI: 10.3390/ijms160819936

31. Sweetman, A.; Champness, N. R.; Saywell, A. On-Surface Chemical Reactions Characterised by Ultra-High Resolution Scanning Probe Microscopy. *Chem. Soc. Rev.* **2020**, *49*, 4189–4202. DOI: 10.1039/D0CS00166J

32. Peng, J.; Guo, J.; Hapala, P.; Cao, D.; Ma, R.; Cheng, B.; Xu, L.; Ondráček, M.; Jelínek, P.; Wang, E.; Jiang, Y. Weakly Perturbative Imaging of Interfacial Water with Submolecular Resolution by Atomic Force Microscopy. *Nat. Commun.* **2018**, *9*, 122. DOI: 10.1038/s41467-017-02635-5

33. Mönig, H.; Hermoso, D. R.; Díaz Arado, O.; Todorović, M.; Timmer, A.; Schüer, S.; Langewisch, G.; Pérez, R.; Fuchs, H. Submolecular Imaging by Noncontact Atomic Force Microscopy with an Oxygen Atom Rigidly Connected to a Metallic Probe. *ACS Nano* **2016**, *10*, 1201–1209. DOI: 10.1021/acsnano.5b06513

34. Mönig, H.; Amirjalayer, S.; Timmer, A.; Hu, Z.; Liu, L.; Díaz Arado, O.; Cnudde, M.; Strassert, C. A.; Ji, W.; Rohlfing, M.; Fuchs, H. Quantitative Assessment of Intermolecular Interactions by Atomic Force Microscopy Imaging Using Copper Oxide Tips. *Nat. Nanotechnol.* **2018**, *13*, 371–375. DOI: 10.1038/s41565-018-0104-4

35. Oinonen, N.; Yakutovich, A. V.; Gallardo, A.; Ondráček, M.; Hapala, P.; Krejčí, O. Advancing Scanning Probe Microscopy Simulations: A Decade of Development in

Probe-Particle Models. *Comput. Phys. Commun.* **2024**, *305*, 109341. DOI: 10.1016/j.cpc.2024.109341

36. Ellner, M.; Pou, P.; Pérez, R. Molecular Identification, Bond Order Discrimination, and Apparent Intermolecular Features in Atomic Force Microscopy Studied with a Charge Density Based Method. *ACS Nano* **2019**, *13*, 786–795. DOI: 10.1021/acsnano.8b08209

37. Xin, X.; Gan, L.-Y.; Van Hove, M. A.; Ren, X.; Wang, H.; Guo, C.-S.; Zhao, Y. Exploring Molecules beyond CO as Tip Functionalizations in High-Resolution Noncontact Atomic Force Microscopy: A First Principles Approach. *ACS Omega* **2016**, *1*, 1004–1009. DOI: 10.1021/acsomega.6b00168

38. Sakai, Y.; Lee, A. J.; Chelikowsky, J. R. First-Principles Atomic Force Microscopy Image Simulations with Density Embedding Theory. *Nano Lett.* **2016**, *16*, 3242–3246. DOI: 10.1021/acs.nanolett.6b00741

39. Fan, D.; Zhang, Y.; Tang, Z.; Chelikowsky, J. R.; Yao, N. Decoding Atomic Landscapes: Integrating Electronic Structure Theory and High-Resolution Atomic Force Microscopy. *J. Chem. Phys.* **2026**, *164*, 021002. DOI: 10.1063/5.0300899

40. Lee, C.; Yang, W.; Parr, R. G. Development of the Colle-Salvetti Correlation-Energy Formula into a Functional of the Electron Density. *Phys. Rev. B* **1988**, *37*, 785–789. DOI: 10.1103/PhysRevB.37.785

41. Becke, A. D. Density-Functional Thermochemistry. III. The Role of Exact Exchange. *J. Chem. Phys.* **1993**, *98*, 5648–5652. DOI: 10.1063/1.464913

42. Grimme, S.; Antony, J.; Ehrlich, S.; Krieg, H. A Consistent and Accurate *ab Initio* Parametrization of Density Functional Dispersion Correction (DFT-D) for the 94 Elements H-Pu. *J. Chem. Phys.* **2010**, *132*, 154104. DOI: 10.1063/1.3382344

43. Cressie, N. A. C. *Statistics for Spatial Data*, revised ed.; John Wiley & Sons: New York, 1993. DOI: 10.1002/9781119115151

44. Bayly, C. I.; Cieplak, P.; Cornell, W.; Kollman, P. A. A Well-Behaved Electrostatic Potential Based Method Using Charge Restraints for Deriving Atomic Charges: The RESP Model. *J. Phys. Chem.* **1993**, *97*, 10269–10280. DOI: 10.1021/j100142a004

45. Shimizu, T. K.; Romero-Muñiz, C.; Stetsovych, O.; Carracedo-Cosme, J.; Ellner, M.; Pou, P.; Oohora, K.; Hayashi, T.; Pérez, R.; Custance, O. Effect of Molecule–Substrate Interactions on the Adsorption of *meso*-Dibenzoporphycene Tautomers Studied by Scanning Probe Microscopy and First-Principles Calculations. *J. Phys. Chem. C* **2020**, *124*, 26759–26768. DOI: 10.1021/acs.jpcc.0c07726

46. Schulze Lammers, B.; Yesilpinar, D.; Timmer, A.; Hu, Z.; Ji, W.; Amirjalayer, S.; Fuchs, H.; Mönig, H. Benchmarking Atomically Defined AFM Tips for Chemical-Selective Imaging. *Nanoscale* **2021**, *13*, 13617–13623. DOI: 10.1039/D1NR04080D

47. Yesilpinar, D.; Schulze Lammers, B.; Timmer, A.; Amirjalayer, S.; Fuchs, H.; Mönig, H. High Resolution Noncontact Atomic Force Microscopy Imaging with Oxygen-Terminated Copper Tips at 78 K. *Nanoscale* **2020**, *12*, 2961–2965. DOI: 10.1039/C9NR10450J

48. Zahl, P.; Yakutovich, A. V.; Ventura-Macías, E.; Carracedo-Cosme, J.; Romero-Muñiz, C.; Pou, P.; Sadowski, J. T.; Hybertsen, M. S.; Pérez, R. Hydrogen Bonded Trimesic Acid Networks on Cu(111) Reveal How Basic Chemical Properties Are Imprinted in HR-AFM Images. *Nanoscale* **2021**, *13*, 18473–18482. DOI: 10.1039/D1NR04471K

49. van der Heijden, N. J.; Hapala, P.; Rombouts, J. A.; van der Lit, J.; Smith, D.; Mutombo, P.; Švec, M.; Jelínek, P.; Swart, I. Characteristic Contrast in $\Delta f_{\text{min}}$ Maps of Organic Molecules Using Atomic Force Microscopy. *ACS Nano* **2016**, *10*, 8517–8525. DOI: 10.1021/acsnano.6b03644

50. Alldritt, B.; Hapala, P.; Oinonen, N.; Urtev, F.; Krejčí, O.; Federici Canova, F.; Kannala, J.; Schulz, F.; Liljeroth, P.; Foster, A. S. Automated Structure Discovery in Atomic Force Microscopy. *Sci. Adv.* **2020**, *6*, eaay6913. DOI: 10.1126/sciadv.aay6913

51. González Lastre, M.; Pou, P.; Wiche, M.; Ebeling, D.; Schirmeisen, A.; Pérez, R. Molecular Identification via Molecular Fingerprint Extraction from Atomic Force Microscopy Images. *J. Cheminform.* **2024**, *16*, 130. DOI: 10.1186/s13321-024-00921-1

52. Valášek, M.; Lindner, M.; Mayor, M. Rigid Multipodal Platforms for Metal Surfaces. *Beilstein J. Nanotechnol.* **2016**, *7*, 374–405. DOI: 10.3762/bjnano.7.34

53. Takamatsu, D.; Fukui, K.-I.; Aroua, S.; Yamakoshi, Y. Photoswitching Tripodal Single Molecular Tip for Noncontact AFM Measurements: Synthesis, Immobilization, and Reversible Configurational Change on Gold Surface. *Org. Biomol. Chem.* **2010**, *8*, 3655–3664. DOI: 10.1039/C002657C

54. Barrera, E.; Thanabalasingam, B.; Addou, R.; Zehra, A.; Allis, D. G.; Asani, A.; Barton, J.; Bernots, T.; Blue, B.; Bottomley, A.; Cheng, D.; Choi, B.; Cowie, M.; Deimert, C.; Drew, M.; Durand, M.; Enright, T.; Freitas, R. A., Jr.; Godfrey, A.; Groome, R.; *et al.* Inverted-Mode Scanning Tunneling Microscopy for Atomically Precise Fabrication. *ACS Nano* **2026**, *20*, 32608–32620. DOI: 10.1021/acsnano.6c15885

55. Hanwell, M. D.; Curtis, D. E.; Lonie, D. C.; Vandermeersch, T.; Zurek, E.; Hutchison, G. R. Avogadro: An Advanced Semantic Chemical Editor, Visualization, and Analysis Platform. *J. Cheminform.* **2012**, *4*, 17. DOI: 10.1186/1758-2946-4-17

56. Rappé, A. K.; Casewit, C. J.; Colwell, K. S.; Goddard, W. A., III; Skiff, W. M. UFF, a Full Periodic Table Force Field for Molecular Mechanics and Molecular Dynamics Simulations. *J. Am. Chem. Soc.* **1992**, *114*, 10024–10035. DOI: 10.1021/ja00051a040

57. Dunning, T. H., Jr. Gaussian Basis Sets for Use in Correlated Molecular Calculations. I. The Atoms Boron through Neon and Hydrogen. *J. Chem. Phys.* **1989**, *90*, 1007–1023. DOI: 10.1063/1.456153

58. Smith, D. G. A.; Burns, L. A.; Simmonett, A. C.; Parrish, R. M.; Schieber, M. C.; Galvelis, R.; Kraus, P.; Kruse, H.; Di Remigio, R.; Alenaizan, A.; James, A. M.; Lehtola, S.; Misiewicz, J. P.; Scheurer, M.; Shaw, R. A.; Schriber, J. B.; Xie, Y.; Glick, Z. L.; Sirianni, D. A.; O'Brien, J. S.; *et al.* Psi4 1.4: Open-Source Software for High-Throughput Quantum Chemistry. *J. Chem. Phys.* **2020**, *152*, 184108. DOI: 10.1063/5.0006002

59. van Duijneveldt, F. B.; van Duijneveldt-van de Rijdt, J. G. C. M.; van Lenthe, J. H. State of the Art in Counterpoise Theory. *Chem. Rev.* **1994**, *94*, 1873–1885. DOI: 10.1021/cr00031a007

60. Ellner, M.; Pavliček, N.; Pou, P.; Schuler, B.; Moll, N.; Meyer, G.; Gross, L.; Pérez, R. The Electric Field of CO Tips and Its Relevance for Atomic Force Microscopy. *Nano Lett.* **2016**, *16*, 1974–1980. DOI: 10.1021/acs.nanolett.5b05251

61. Wendland, H. Piecewise Polynomial, Positive Definite and Compactly Supported Radial Functions of Minimal Degree. *Adv. Comput. Math.* **1995**, *4*, 389–396. DOI: 10.1007/BF02123482

62. Mal, I.; Kočí, M.; Nicolini, P.; Hapala, P. GridFF: Efficient Simulation of Organic Molecules on Rigid Substrates. *J. Chem. Theory Comput.* **2025**, *21*, 12214–12226. DOI: 10.1021/acs.jctc.5c01223

63. Bitzek, E.; Koskinen, P.; Gähler, F.; Moseler, M.; Gumbsch, P. Structural Relaxation Made Simple. *Phys. Rev. Lett.* **2006**, *97*, 170201. DOI: 10.1103/PhysRevLett.97.170201

64. Giessibl, F. J. A Direct Method to Calculate Tip–Sample Forces from Frequency Shifts in Frequency-Modulation Atomic Force Microscopy. *Appl. Phys. Lett.* **2001**, *78*, 123–125. DOI: 10.1063/1.1335546

65. https://github.com/Probe-Particle/ppafm/tree/PhotonMap_update_1/tests/Interpolation

66. https://doi.org/10.5281/zenodo.24972483

67. Gaus, M.; Goez, A.; Elstner, M. Parametrization and Benchmark of DFTB3 for Organic Molecules. *J. Chem. Theory Comput.* **2013**, *9*, 338–354. DOI: 10.1021/ct300849w

68. Hourahine, B.; Aradi, B.; Blum, V.; Bonafé, F.; Buccheri, A.; Camacho, C.; Cevallos, C.; Deshaye, M. Y.; Dumitrică, T.; Dominguez, A.; Ehlert, S.; Elstner, M.; van der Heide, T.; Hermann, J.; Irle, S.; Kranz, J. J.; Köhler, C.; Kowalczyk, T.; Kubař, T.; Lee, I. S.; *et al.* DFTB+, a Software Package for Efficient Approximate Density Functional Theory Based Atomistic Simulations. *J. Chem. Phys.* **2020**, *152*, 124101. DOI: 10.1063/1.5143190

69. Weigend, F.; Ahlrichs, R. Balanced Basis Sets of Split Valence, Triple Zeta Valence and Quadruple Zeta Valence Quality for H to Rn: Design and Assessment of Accuracy. *Phys. Chem. Chem. Phys.* **2005**, *7*, 3297–3305. DOI: 10.1039/B508541A

70. Sun, Q.; Zhang, X.; Banerjee, S.; Bao, P.; Barbry, M.; Blunt, N. S.; Bogdanov, N. A.; Booth, G. H.; Chen, J.; Cui, Z.-H.; Eriksen, J. J.; Gao, Y.; Guo, S.; Hermann, J.; Hermes, M. R.; Koh, K.; Koval, P.; Lehtola, S.; Li, Z.; Liu, J.; *et al.* Recent Developments in the PySCF Program Package. *J. Chem. Phys.* **2020**, *153*, 024109. DOI: 10.1063/5.0006074

# Supporting Information

# How To Make Good AFM Tip Terminations?

*Mithun Manikandan, Paolo Nicolini, Prokop Hapala**

Institute of Physics (FZU), Czech Academy of Sciences, Na Slovance 2, 182 00 Prague, Czech Republic

* hapala@fzu.cz

The computational methods and simulation parameters used to obtain the results presented in this Supporting Information are described in the Methods section of the main text. Unless otherwise specified, tip-sample interaction energies were calculated at the B3LYP-D3[1-3] level of theory with the cc-pVDZ basis set[4] using the Psi4 quantum chemistry package,[5] and with counterpoise correction for basis-set superposition error.[6] The computational data and detailed instructions for reproducing the workflow are available through Zenodo[7] and the PP-AFM GitHub repository,[8] respectively.

Electrostatic potential maps, restrained electrostatic potential (RESP) partial charges,[9] and molecular dipole and quadrupole moments were obtained using the optimized molecular geometries and the level of theory described in the Methods section of the main text. The calculated partial charges and multipole moments are summarized in Table S1.

| Tip termination | RESP charges (*e*) | Dipole moment (D) | Quadrupole moment (D Å) |
| --- | --- | --- | --- |
| $CO$ | -0.021 (O)<br>+0.021 (C) | 0.180 | -2.015 |
| $CO_2$ | -0.326 (O)<br>+0.652 (C) | 0.000 | -4.244 |
| $N_2$ | 0.000 (N) | 0.000 | -1.659 |
| $H_2CO$ | -0.353 (O)<br>+0.343 (C)<br>+0.005 (H) | 2.070 | -0.108 ($\Theta_{\parallel}$)<br>+0.254 ($\Delta\Theta_{\perp}$) |
| $HCN$ | -0.298 (N)<br>+0.084 (C)<br>+0.214 (H) | 2.795 | +2.229 |
| $NH_3$ | -0.849 (N)<br>+0.283 (H) | 1.685 | -2.069 |
| $H_2O$ | -0.682 (O)<br>+0.341 (H) | 1.938 | -0.003 ($\Theta_{\parallel}$)<br>-3.999 ($\Delta\Theta_{\perp}$) |
| $HF$ | -0.413 (F)<br>+0.413 (H) | 1.818 | +2.095 |
| $C_6H_6$ | +0.095 (H)<br>-0.095 (C) | 0.000 | -7.063 |
| $CH_4$ | +0.078 (H)<br>-0.312 (C) | 0.000 | 0.000 |
| $C_2H_2$ | +0.269 (H)<br>-0.269 (C) | 0.000 | +6.341 |

**Table S1. RESP partial charges and dipole and quadrupole moments of the investigated molecular tips.** Quadrupole moments are expressed in the Buckingham traceless convention with respect to the molecular center of mass. Unless otherwise indicated, the reported quadrupole moment corresponds to the component along the principal molecular symmetry axis ($\Theta_{\parallel}$). For non-axially symmetric molecules, the transverse anisotropy ($\Delta\Theta_{\perp} = \Theta_{xx} - \Theta_{yy}$) is additionally reported, with the $x$-axis perpendicular to the molecular plane and the $z$-axis along the principal symmetry axis. For $C_6H_6$, the reported quadrupole component corresponds to the axis perpendicular to the molecular plane.

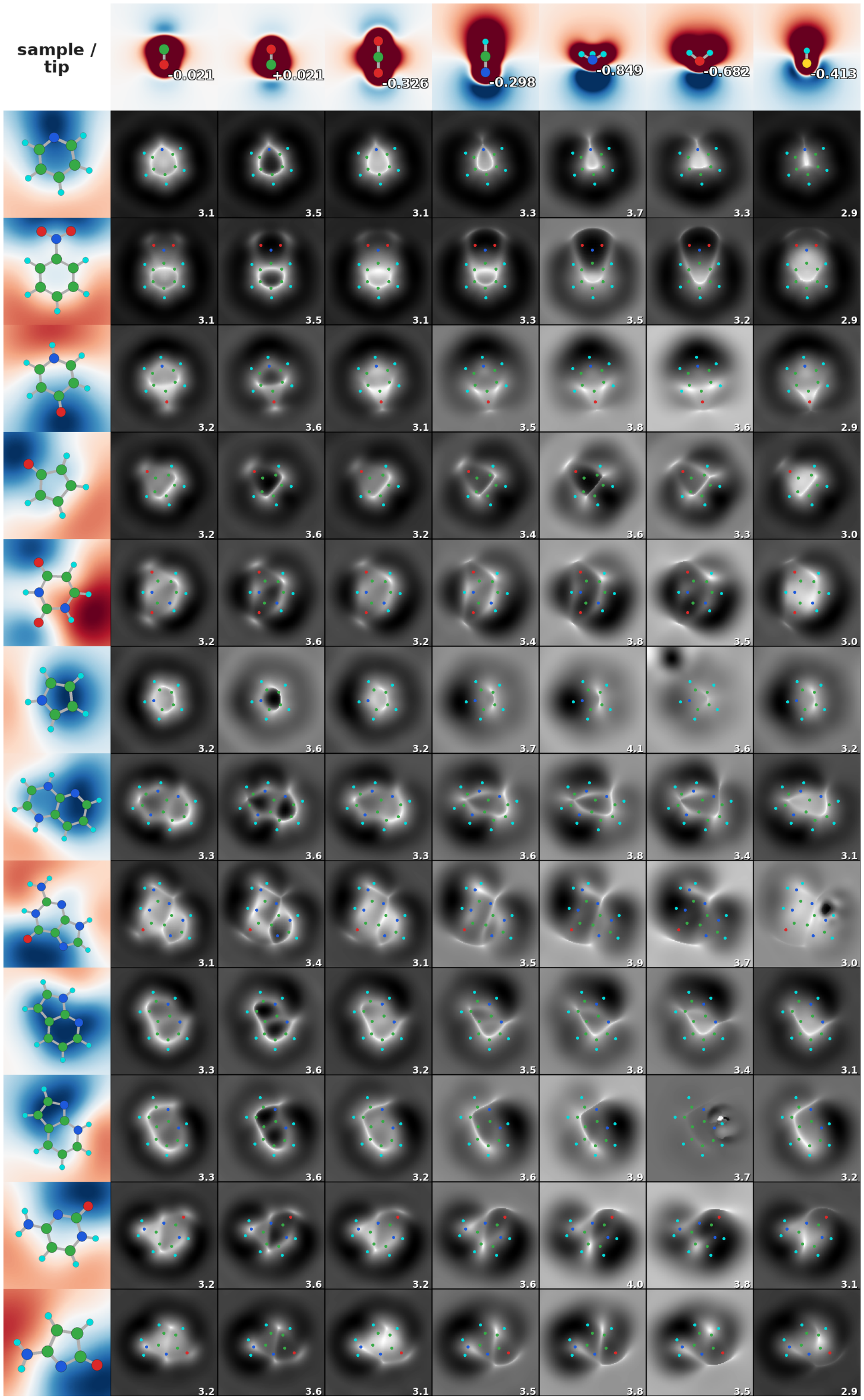

**Figure S1. Simulated AFM $\Delta f$ images of the 12 investigated molecules containing N- and O-based functional groups obtained with C-, N-, O- and F-facing probes.** All simulations were performed at a lateral stiffness of 0.5 N/m. The imaging height selected for each tip-sample combination according to the criteria described in the Methods is indicated in Å in the lower right corner of the corresponding AFM image. The graphical conventions are the same as in Figure 1 of the main text.

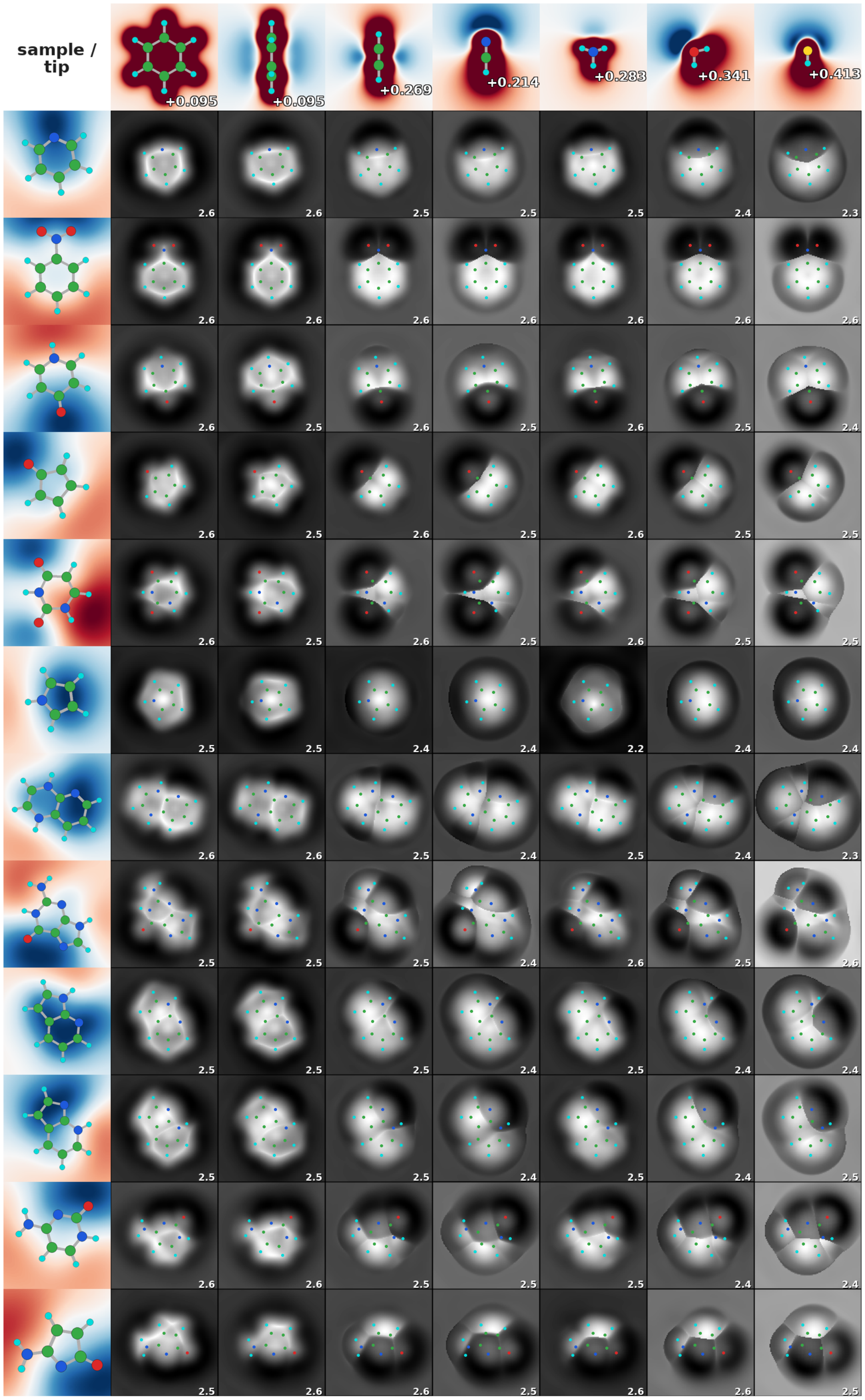

**Figure S2. Simulated AFM $\Delta f$ images of the 12 investigated molecules containing N- and O-based functional groups obtained with H-facing probes.** Two orientations of $C_6H_6$ are included. All simulations were performed at a lateral stiffness of 0.5 N/m. The imaging height selected for each tip-sample combination according to the criteria described in the Methods is indicated in Å in the lower right corner of the corresponding AFM image. The graphical conventions are the same as in Figure 1 of the main text.

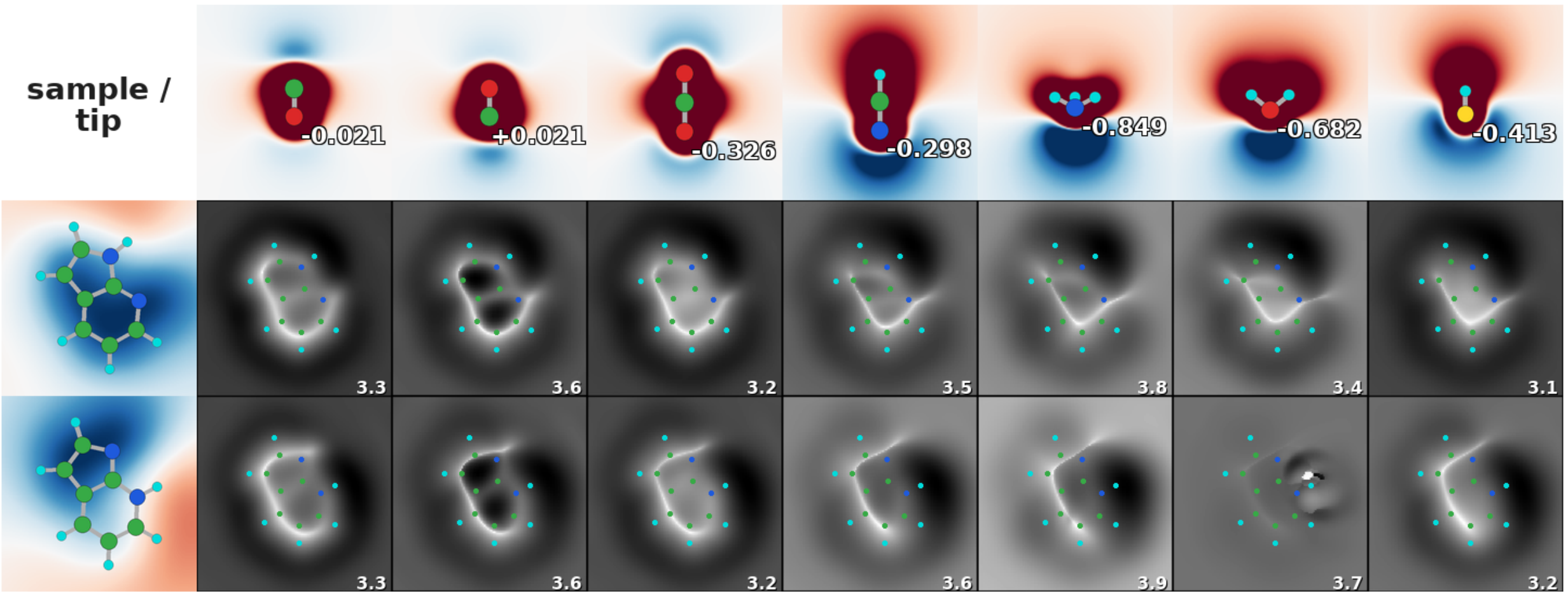

**Figure S3. Simulated AFM $\Delta f$ images of 7-azaindole and its tautomer obtained with C-, N-, O- and F-facing probes.** All simulations were performed at a lateral stiffness of 0.5 N/m. The imaging height selected for each tip-sample combination according to the criteria described in the Methods is indicated in Å in the lower right corner of the corresponding AFM image. The graphical conventions are the same as in Figure 1 of the main text.

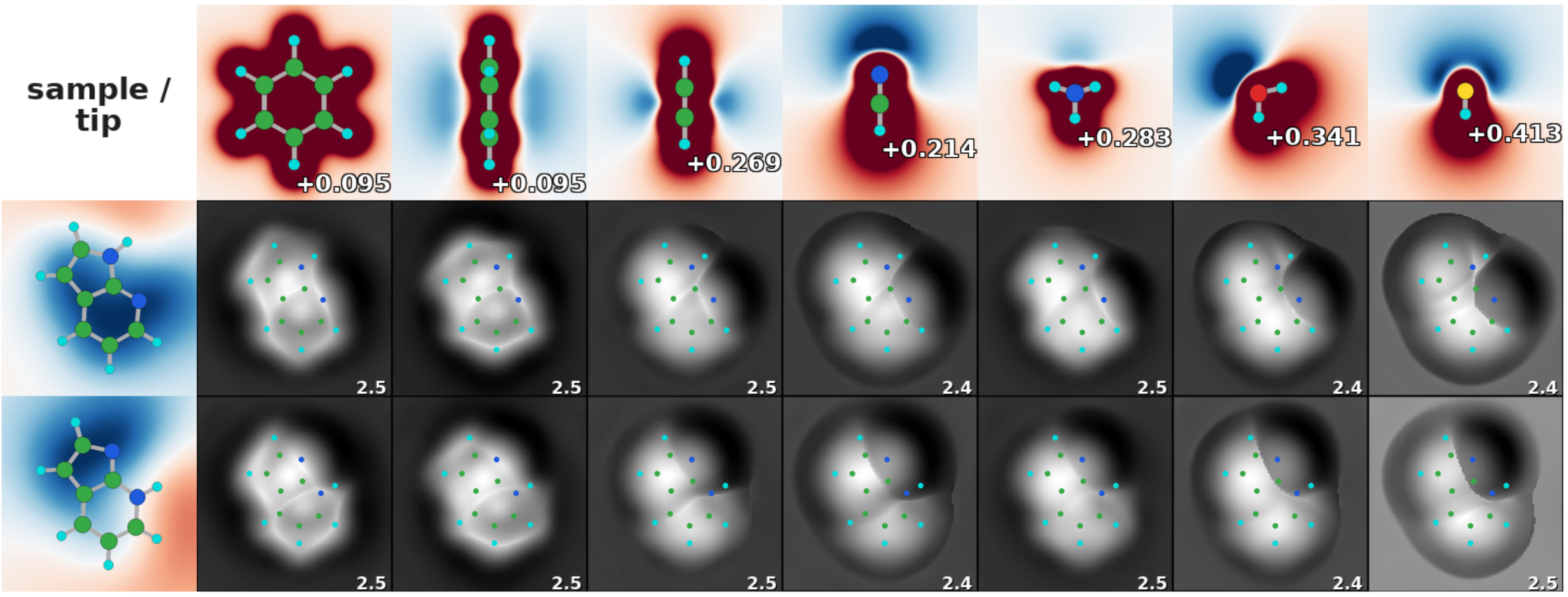

**Figure S4. Simulated AFM $\Delta f$ images of 7-azaindole and its tautomer obtained with H-facing probes.** Two orientations of $C_6H_6$ are included. All simulations were performed at a lateral stiffness of 0.5 N/m. The imaging height selected for each tip-sample combination according to the criteria described in the Methods is indicated in Å in the lower right corner of the corresponding AFM image. The graphical conventions are the same as in Figure 1 of the main text.

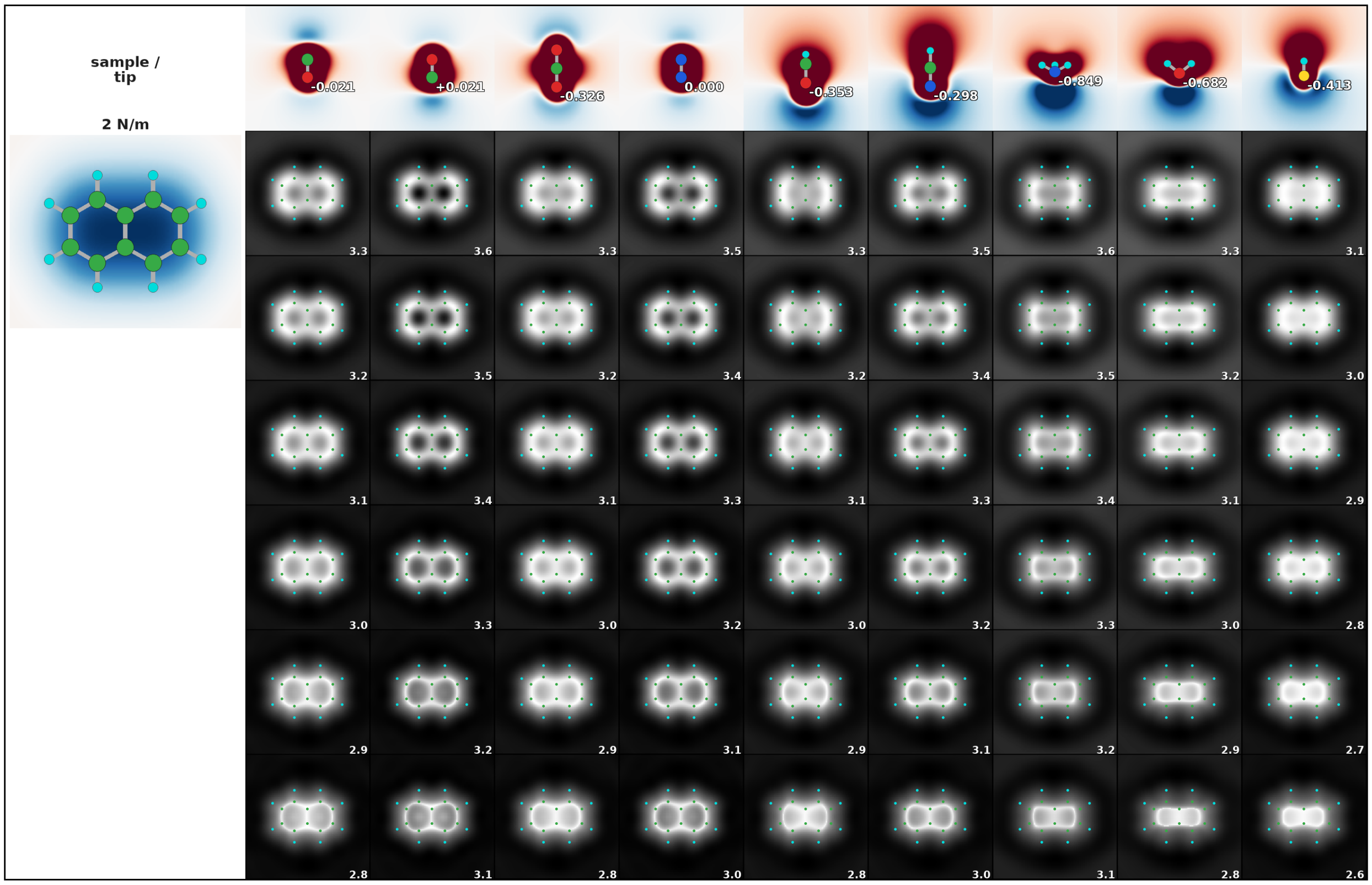

**Figure S5. Simulated AFM $\Delta f$ images of naphthalene obtained with C-, N-, O- and F-facing probes at a lateral stiffness of 2 N/m.** Images are shown at different tip-sample separations to illustrate the height dependence of structural contrast and geometrical distortions. The imaging heights are indicated in Å. The graphical conventions are the same as in Figure 1 of the main text.

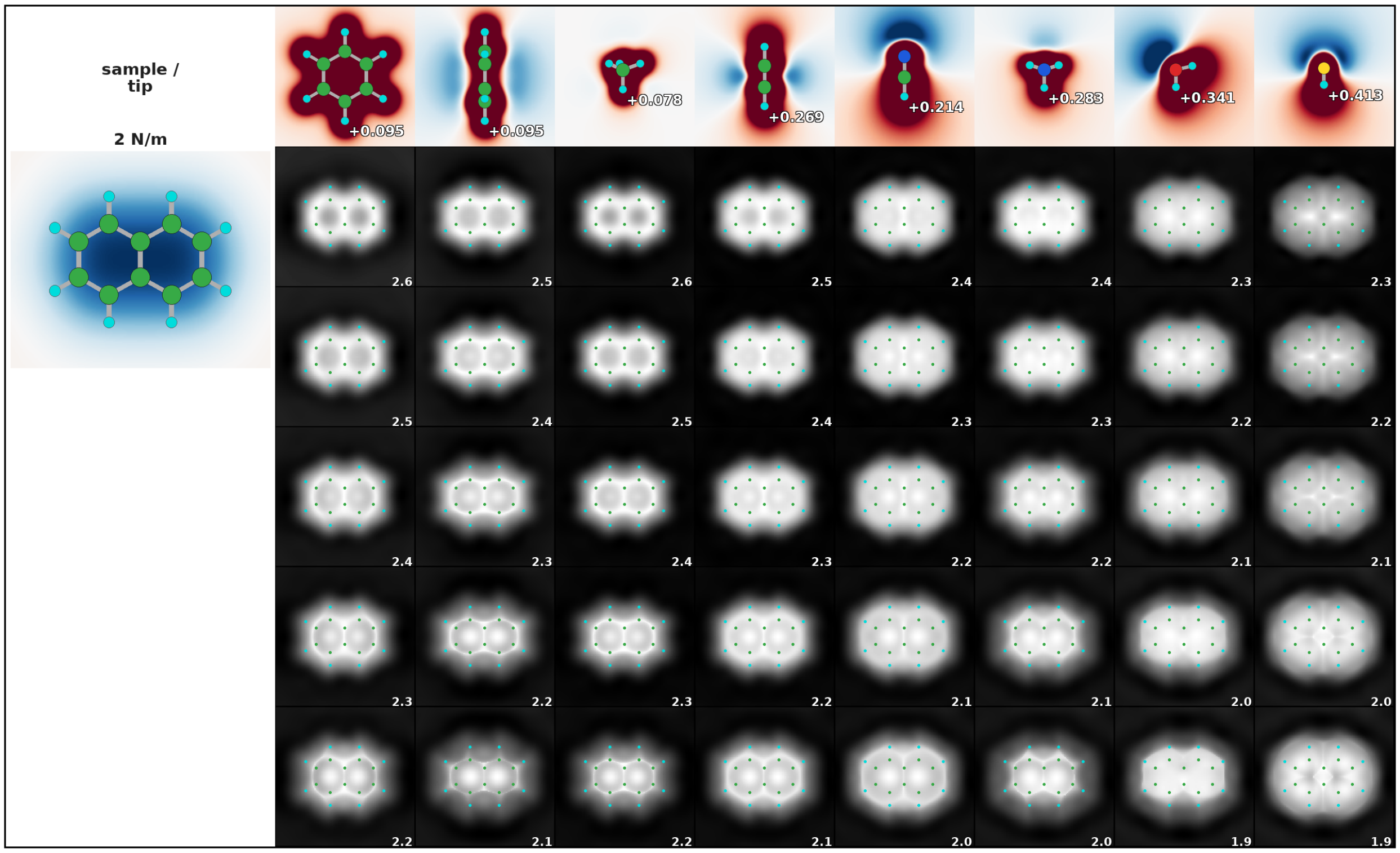

**Figure S6. Simulated AFM $\Delta f$ images of naphthalene obtained with H-facing probes at a lateral stiffness of 2 N/m.** Images are shown at different tip-sample separations to illustrate the height dependence of structural contrast and geometrical distortions. The imaging heights are indicated in Å. The graphical conventions are the same as in Figure 1 of the main text.

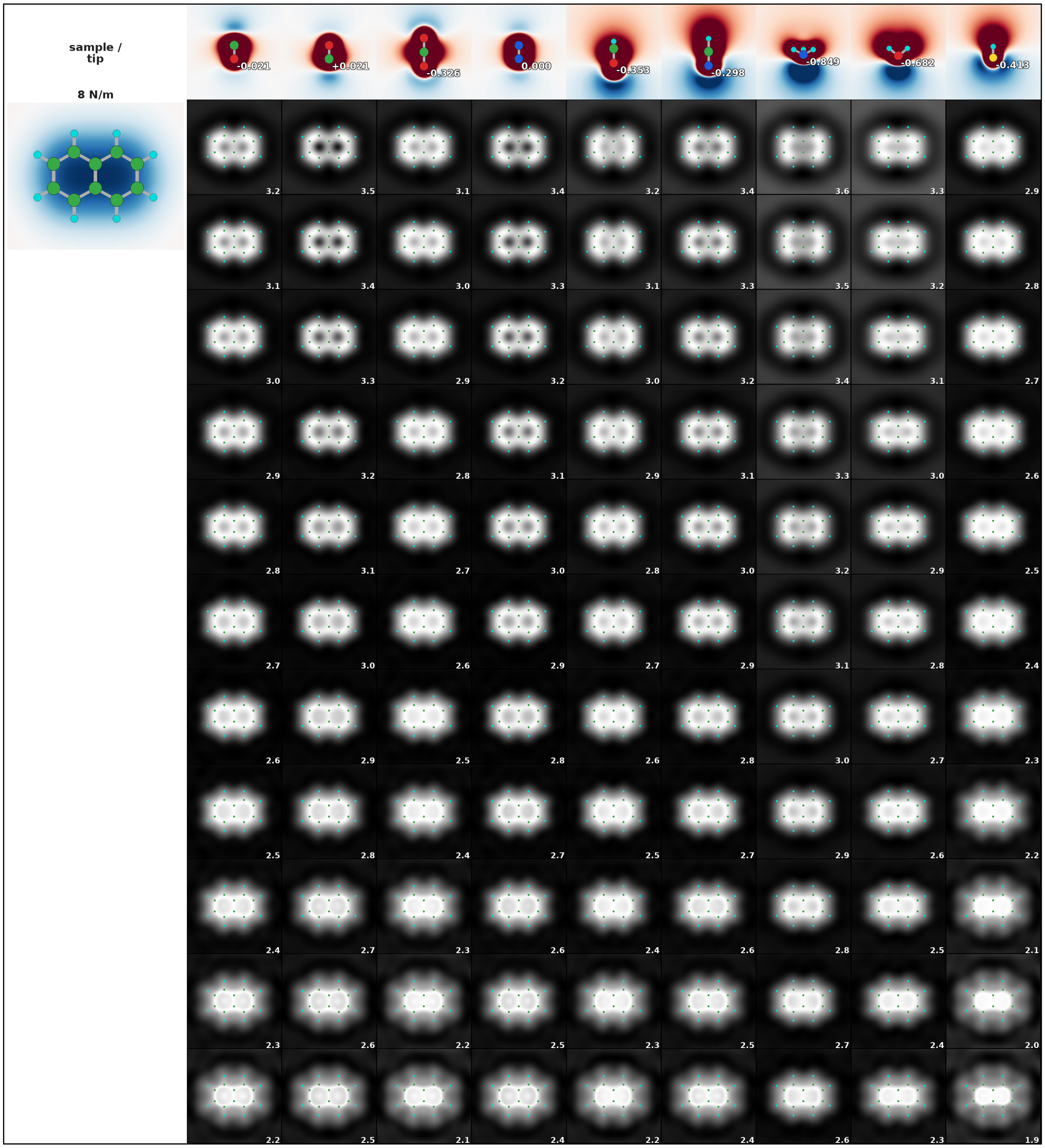

**Figure S7. Simulated AFM $\Delta f$ images of naphthalene obtained with C-, N-, O- and F-facing probes at a lateral stiffness of 8 N/m.** Images are shown at different tip-sample separations to illustrate the height dependence of structural contrast and geometrical distortions. The imaging heights are indicated in Å. The graphical conventions are the same as in Figure 1 of the main text.

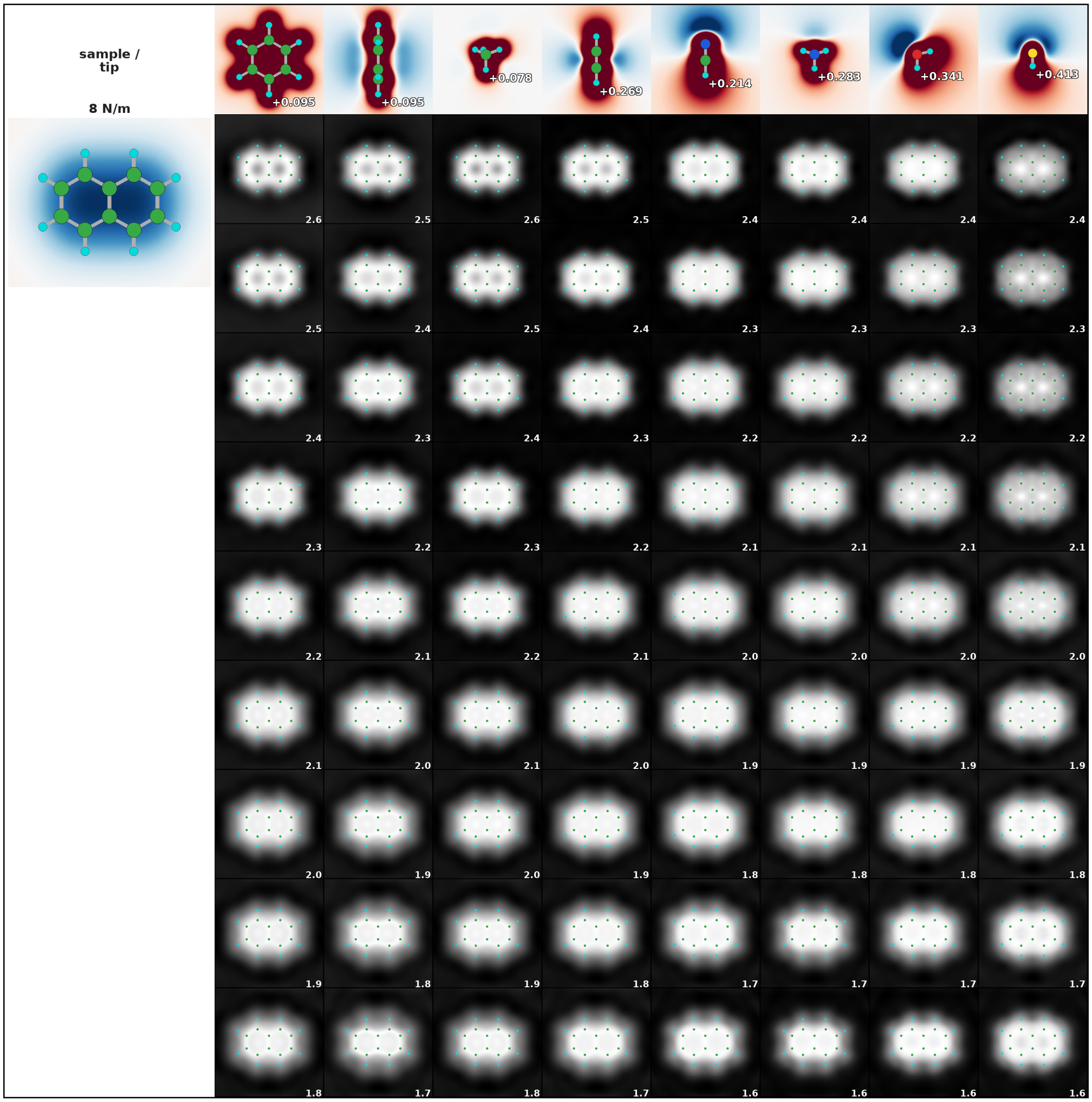

**Figure S8. Simulated AFM $\Delta f$ images of naphthalene obtained with H-facing probes at a lateral stiffness of 8 N/m.** Images are shown at different tip-sample separations to illustrate the height dependence of structural contrast and geometrical distortions. The imaging heights are indicated in Å. The graphical conventions are the same as in Figure 1 of the main text.

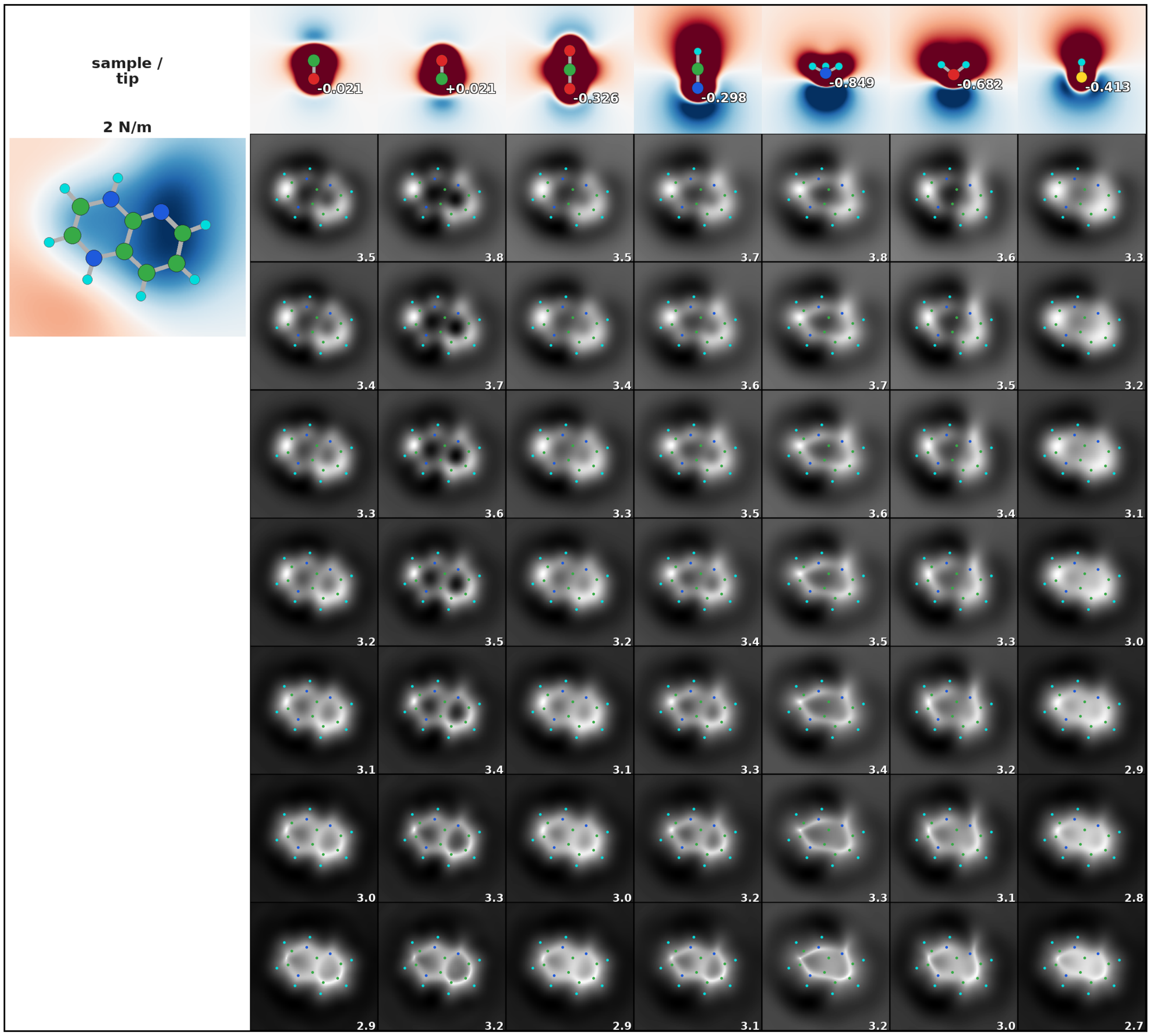

**Figure S9. Simulated AFM $\Delta f$ images of 1,4-dihydro-1,4,5-triazanaphthalene obtained with C-, N-, O- and F-facing probes at a lateral stiffness of 2 N/m.** Images are shown at different tip-sample separations to illustrate the height dependence of structural and chemical contrast. The imaging heights are indicated in Å. The graphical conventions are the same as in Figure 1 of the main text.

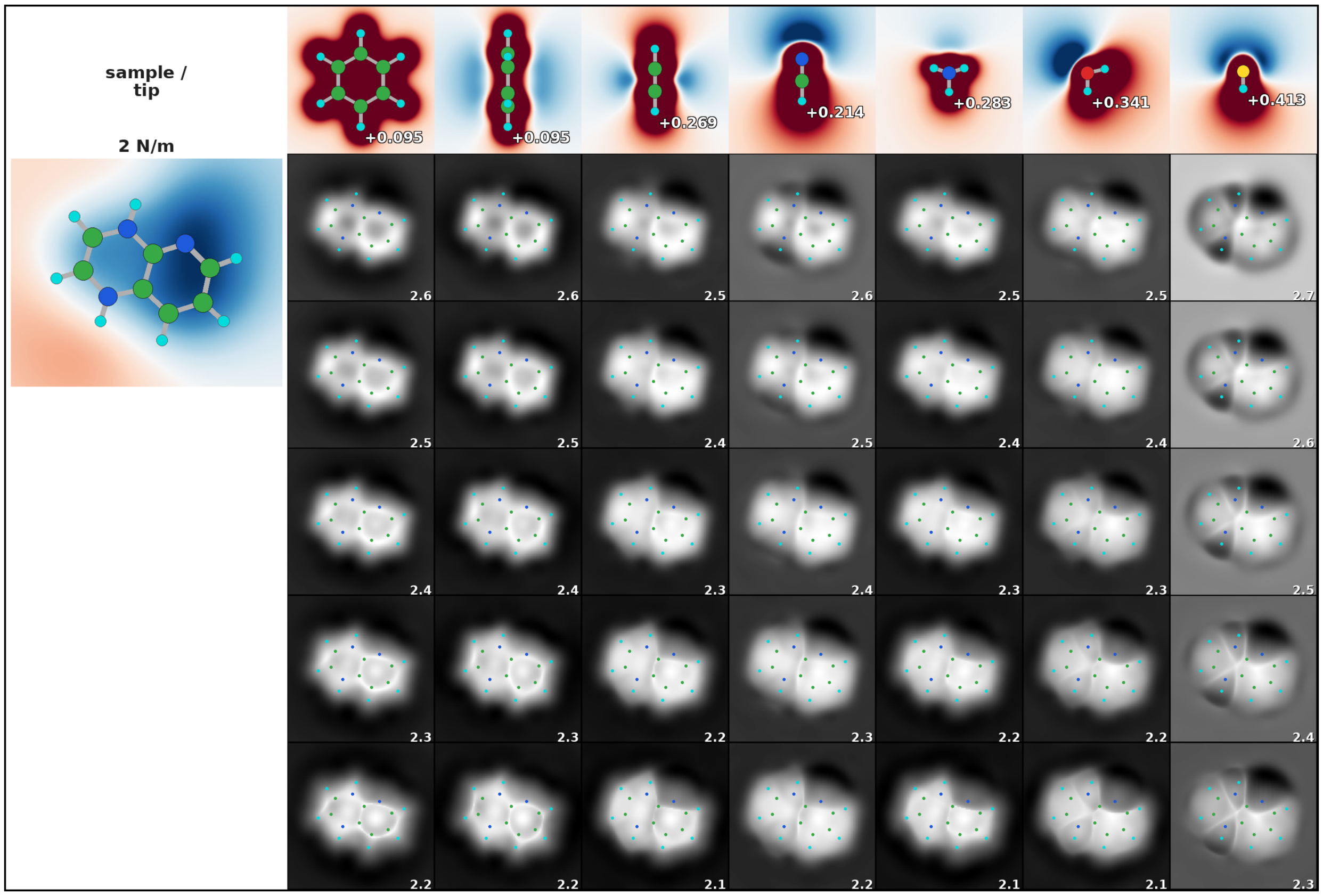

**Figure S10. Simulated AFM $\Delta f$ images of 1,4-dihydro-1,4,5-triazanaphthalene obtained with H-facing probes at a lateral stiffness of 2 N/m.** Images are shown at different tip-sample separations to illustrate the height dependence of structural and chemical contrast. The imaging heights are indicated in Å. The graphical conventions are the same as in Figure 1 of the main text.

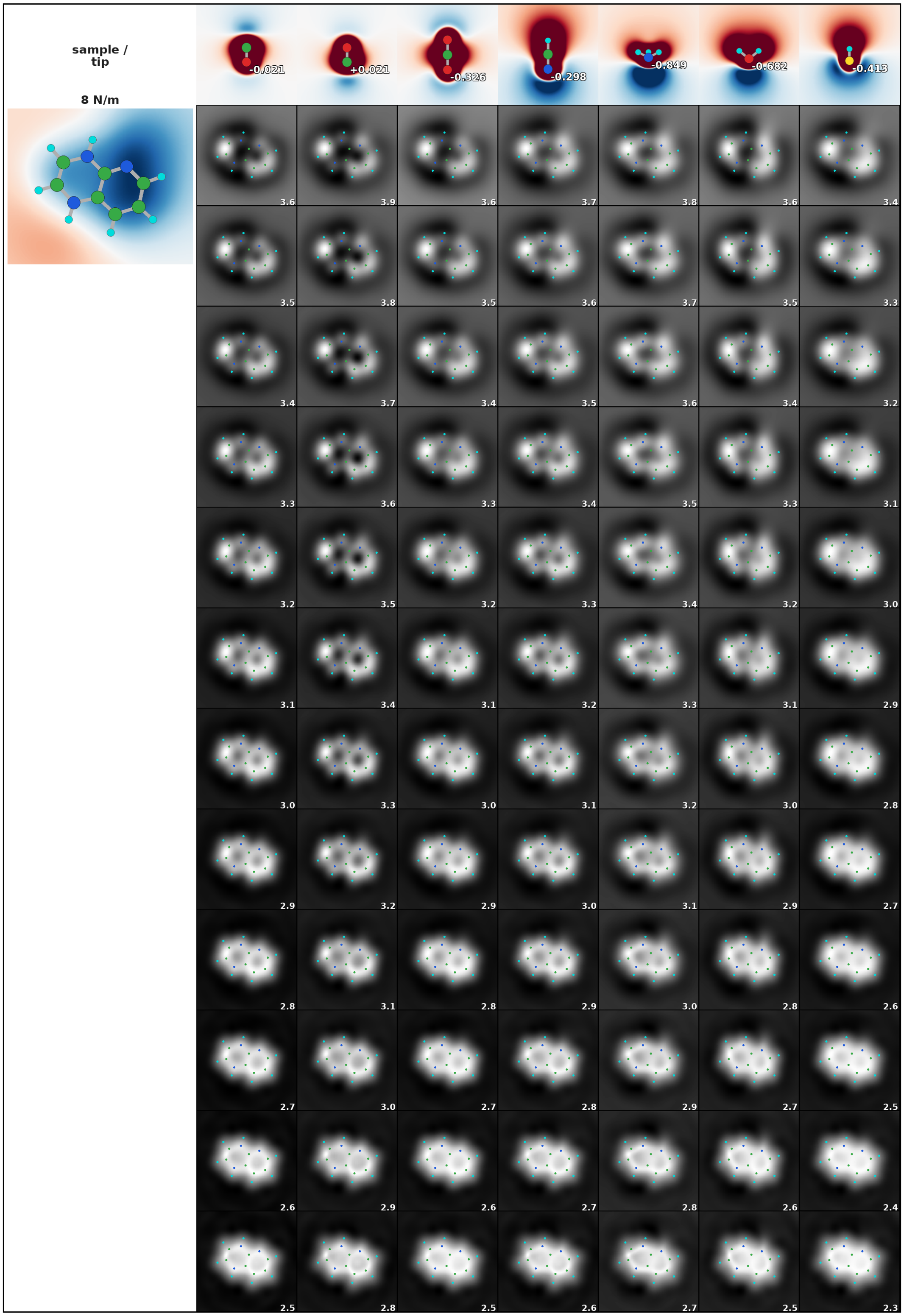

**Figure S11. Simulated AFM $\Delta f$ images of 1,4-dihydro-1,4,5-triazanaphthalene obtained with C-, N-, O- and F-facing probes at a lateral stiffness of 8 N/m.** Images are shown at different tip-sample separations to illustrate the height dependence of structural and chemical contrast. The imaging heights are indicated in Å. The graphical conventions are the same as in Figure 1 of the main text.

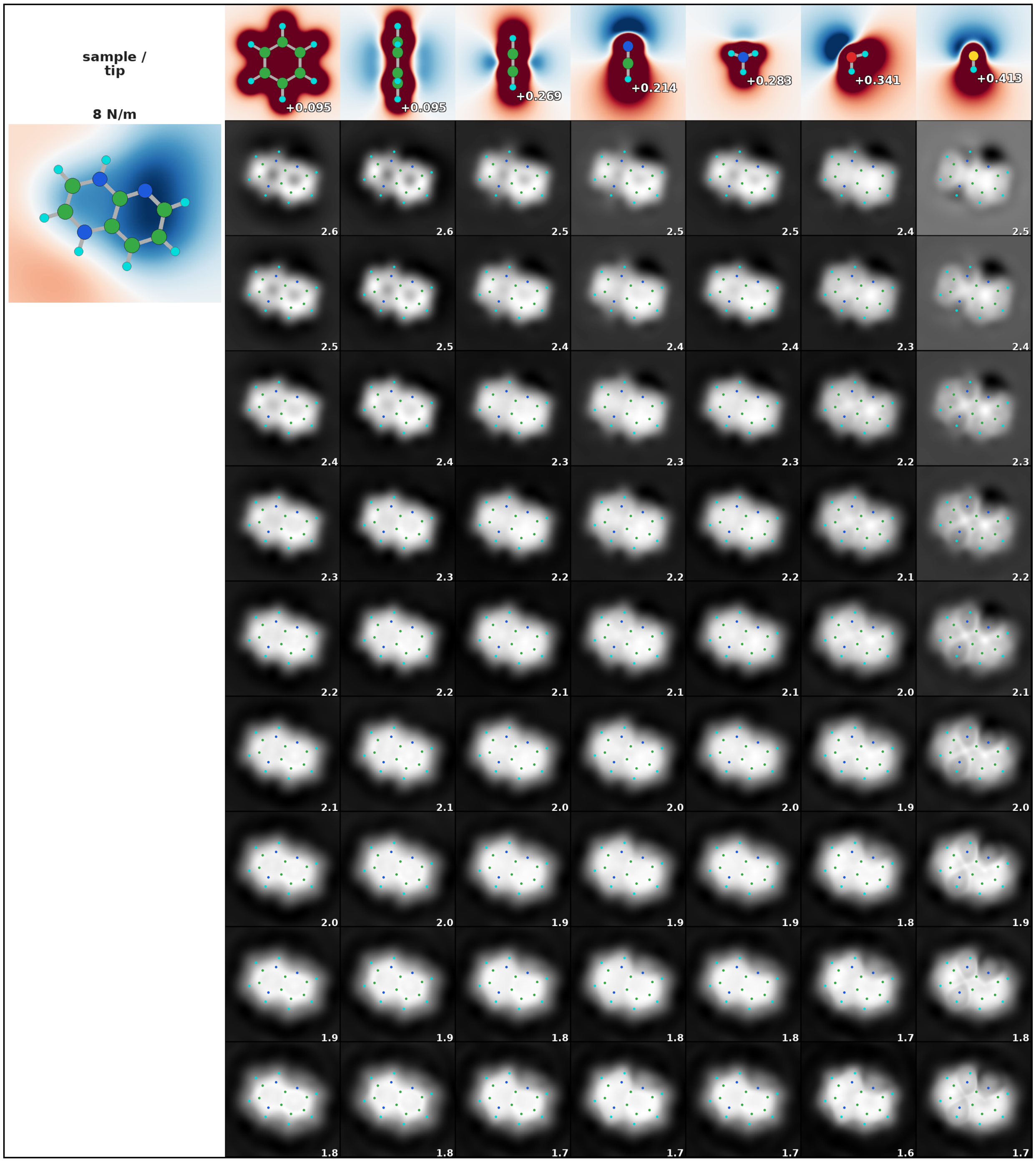

**Figure S12. Simulated AFM $\Delta f$ images of 1,4-dihydro-1,4,5-triazanaphthalene obtained with H-facing probes at a lateral stiffness of 8 N/m.** Images are shown at different tip-sample separations to illustrate the height dependence of structural and chemical contrast. The imaging heights are indicated in Å. The graphical conventions are the same as in Figure 1 of the main text.

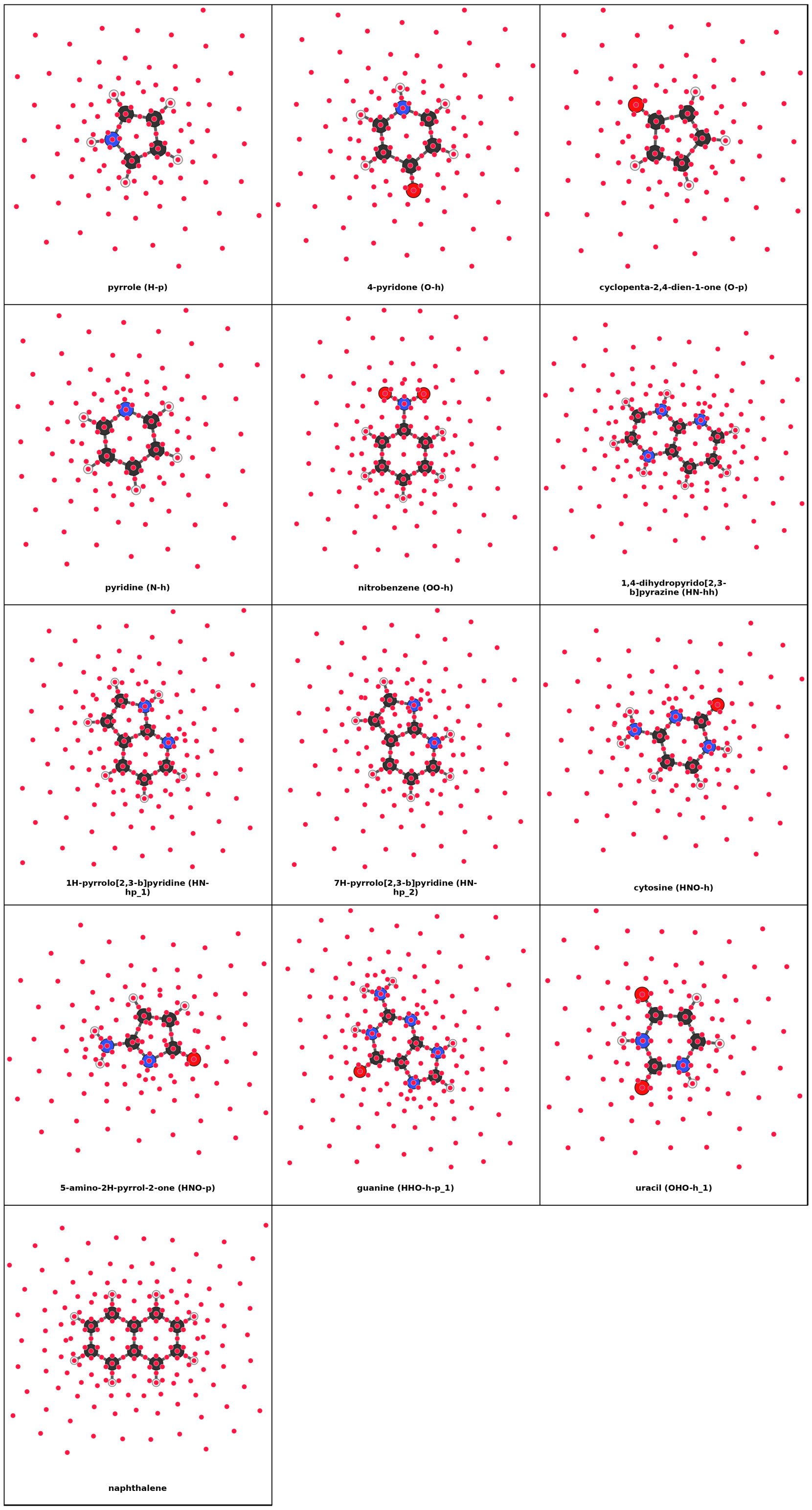

**Figure S13. Non-uniform lateral sampling grids used for the DFT calculations of tip-sample interaction energies.** The sampling grids are adapted to the geometry of each sample molecule, with a higher density of sampling points above atoms, bonds and ring centers and progressively sparser sampling at larger lateral distances from the molecular framework. The IUPAC or common name of each molecule is given below the corresponding grid, followed in parentheses by the identifier used in the supplementary dataset.[7]

# References

1. Lee, C.; Yang, W.; Parr, R. G. Development of the Colle-Salvetti Correlation-Energy Formula into a Functional of the Electron Density. *Phys. Rev. B* **1988**, *37*, 785–789. DOI: 10.1103/PhysRevB.37.785
2. Becke, A. D. Density-Functional Thermochemistry. III. The Role of Exact Exchange. *J. Chem. Phys.* **1993**, *98*, 5648–5652. DOI: 10.1063/1.464913
3. Grimme, S.; Antony, J.; Ehrlich, S.; Krieg, H. A Consistent and Accurate *ab Initio* Parametrization of Density Functional Dispersion Correction (DFT-D) for the 94 Elements H-Pu. *J. Chem. Phys.* **2010**, *132*, 154104. DOI: 10.1063/1.3382344
4. Dunning, T. H., Jr. Gaussian Basis Sets for Use in Correlated Molecular Calculations. I. The Atoms Boron through Neon and Hydrogen. *J. Chem. Phys.* **1989**, *90*, 1007–1023. DOI: 10.1063/1.456153
5. Smith, D. G. A.; Burns, L. A.; Simmonett, A. C.; Parrish, R. M.; Schieber, M. C.; Galvelis, R.; Kraus, P.; Kruse, H.; Di Remigio, R.; Alenaizan, A.; James, A. M.; Lehtola, S.; Misiewicz, J. P.; Scheurer, M.; Shaw, R. A.; Schriber, J. B.; Xie, Y.; Glick, Z. L.; Sirianni, D. A.; O'Brien, J. S.; *et al.* Psi4 1.4: Open-Source Software for High-Throughput Quantum Chemistry. *J. Chem. Phys.* **2020**, *152*, 184108. DOI: 10.1063/5.0006002
6. van Duijneveldt, F. B.; van Duijneveldt-van de Rijdt, J. G. C. M.; van Lenthe, J. H. State of the Art in Counterpoise Theory. *Chem. Rev.* **1994**, *94*, 1873–1885. DOI: 10.1021/cr00031a007
7. https://doi.org/10.5281/zenodo.24972483
8. https://github.com/Probe-Particle/ppafm/tree/PhotonMap_update_1/tests/Interpolation
9. Bayly, C. I.; Cieplak, P.; Cornell, W.; Kollman, P. A. A Well-Behaved Electrostatic Potential Based Method Using Charge Restraints for Deriving Atomic Charges: The RESP Model. *J. Phys. Chem.* **1993**, *97*, 10269–10280. DOI: 10.1021/j100142a004